\documentclass[a4paper,11pt]{article}
\pdfoutput=1 % if your are submitting a pdflatex (i.e. if you have
\usepackage{jcappub} % for details on the use of the package, please
\usepackage[T1]{fontenc} % if needed
\usepackage{enumitem}
\usepackage{subcaption}

\usepackage[normalem]{ulem}

\title{\boldmath From spherical CMB maps to cosmological constraints: neural Wiener filtering and optimal quadratic power spectrum estimation}

\author[a,b,1]{Bel\'en Costanza,\note{Corresponding author.}}
\author[c]{Claudia G. Sc\'occola,}
\author[d]{Mat{\'\i}as Zaldarriaga}
\author[]{et al.}

\affiliation[a]{ Facultad de Ciencias Astron\'omicas y Geof\'isicas, Universidad Nacional de La Plata, Observatorio Astron\'omico, Paseo del Bosque, B1900FWA La Plata, Argentina }
\affiliation[b]{ Instituto de Astrof\'isica de La Plata (CONICET-UNLP), Paseo del Bosque S/N, Argentina}
\affiliation[c]{Departamento de F\'isica, FCFM, Universidad de Chile, Blanco Encalada 2008, Santiago, Chile}
\affiliation[d]{School of Natural Sciences, Institute for Advanced Study, 1 Einstein Drive, Princeton, NJ 08540, USA}

\emailAdd{belen@fcaglp.unlp.edu.ar}
\emailAdd{claudia.scoccola@uchile.cl}
\emailAdd{matiasz@ias.edu}

\abstract{We present an extension of our neural network-based Wiener filtering framework for Cosmic Microwave Background (CMB) polarization to realistic partial-sky observations on the sphere. The method combines Wiener-filtered map reconstruction with an Optimal Quadratic Estimator (OQE) to recover the underlying $B$-mode power spectrum and constrain cosmological parameters. To retain the computational advantages of a two-dimensional convolutional U-Net architecture, spherical $Q$ and $U$ maps are projected onto regular planar grids before Wiener filtering. 
We show that the Equidistant projection minimizes the distortions 
and mode mixing introduced by this procedure.
We test the complete pipeline using two partial-sky configurations representative of the Simons Observatory and QUBIC, including inhomogeneous noise and realistic sky coverage. The OQE recovers input power spectra that differ from the fiducial model used to construct the estimator and yields smaller bandpower uncertainties than the standard pseudo-$C_\ell$ approach, with the largest improvement at low multipoles, where the primordial $B$-mode contribution is most relevant. For the SO-like survey geometry, constraining $r$ and $A_L$ from $B$-mode
bandpowers over $24 \le \ell < 927$, the OQE reduces the marginalized
uncertainties by $12$--$13\%$ on $r$ and $9$--$11\%$ on $A_L$ relative to the pseudo-$C_\ell$
estimator with C1 apodizations of $5^\circ$ and $10^\circ$, while the OQE does not require mask apodization. Parameter inference over 200 independent realizations shows no appreciable systematic offset in the recovered parameters, and the residual shifts associated with the choice of 
fiducial cosmology are substantially reduced after a single iterative 
update.}

\begin{document}
\maketitle
\flushbottom

\section{Introduction}
\label{sec:intro}

The Cosmic Microwave Background (CMB) is the relic radiation from the early Universe and constitutes one of the key observational pillars of the standard cosmological model, $\Lambda$CDM. High-precision measurements of temperature and polarization anisotropies of the CMB enable tight constraints on cosmological parameters~\citep{2020A&A...641A...6P}, making it one of the richest sources of information about the origin and evolution of the Universe. 

In particular, the standard cosmological model postulates a period of exponential expansion, known as inflation, occurring within a fraction of a second after the Big Bang. This paradigm resolves several theoretical issues~\citep{1981PhRvD..23..347G, 1982PhLB..108..389L}, such as the horizon and flatness problems, and sets the initial conditions for the primordial perturbations that later grew into the large-scale structure of the Universe. Moreover, inflation can generate tensor perturbations associated with primordial gravitational waves, which would leave a distinct signature in the CMB polarization in the form of a curl-like pattern known as B-modes~\citep{1997PhRvD..55.1830Z, 1997PhRvD..55.7368K}.

The detection of the primordial B-mode signal remains a major observational challenge. Its measurement would place strong constraints on inflationary models. However, CMB polarization is dominated by E-modes (primarily sourced by scalar perturbations), while B-modes constitute a much fainter signal. In addition, the latter are significantly contaminated by astrophysical foregrounds, such as Galactic dust and synchrotron emission~\citep{2021PhRvL.127o1301A}.

Although the E-mode polarization pattern has already been measured by WMAP~\citep{2013ApJS..208...20B}, Planck~\citep{2020A&A...641A...5P, 2020A&A...641A...6P}, ACT~\citep{2020JCAP...12..047A, 2020JCAP...12..045C} and SPTpol~\citep{2018ApJ...852...97H}, several ongoing experiments aim to achieve the sensitivity required to detect the primordial B-mode polarization, like Lite-Bird~\citep{2020SPIE11443E..2FH}, Simons Observatory (SO)~\citep{2019JCAP...02..056A} and QUBIC (Q $\&$ U Bolometric Interferometer for Cosmology)~\citep{Hamilton2022}. The amplitude of this signal is commonly parameterized by the tensor-to-scalar ratio, $r$, which quantifies the relative contribution of tensor to scalar perturbations. The current tightest observational constraint places an upper limit of $ r < 0.032$ (at $95 \%$ confidence level)~\citep{2022ApJ...941..110C, 2022PhRvD.105h3524T}. 

Maximizing the extraction of cosmological information from CMB observations requires not only technological advances but also sophisticated data analysis tools. The accuracy of cosmological parameter inference depends critically on the precision of the power spectrum estimation, which in turn relies on the reconstructed CMB sky map obtained from the raw time-ordered data (TOD)~\citep{1997PhRvD..55.5895T}. Each stage of CMB data analysis involves a compression of the dataset into a more manageable form, with potential information loss at every step. 

In previous works, we addressed the optimal reconstruction of temperature~\citep{2024JCAP...04..041C} and polarization maps~\citep{2025JCAP...05..058C} using a neural network that emulates the Wiener filter (WF), enabling more efficient map reconstruction than conjugate gradient methods~\citep{2023BAAA...64..193C}. For a Gaussian signal model, the WF yields the maximum a posteriori (MAP) estimate of the signal given the data~\citep{1995ApJ...449..446Z}. More generally, the WF provides the minimum-variance linear estimate given the assumed signal and noise statistics, and can reconstruct fields from noisy and incomplete observations~\citep{Wiener1949,1995ApJ...449..446Z}.

In~\cite{Seljak:1997wx}, it was shown that optimal power spectrum estimation is closely connected to signal reconstruction, with the minimum-variance power spectrum estimator expressed in terms of the Wiener-filtered field. Building on this connection, in our previous work~\citep{2024JCAP...04..041C, 2025JCAP...05..058C}, we use the computational efficiency of our trained WF models to implement the simulation-based optimal quadratic estimator proposed by~\citep{2017JCAP...12..009S, 2019JCAP...10..035H}.

In particular, in~\cite{2025JCAP...05..058C} we compared the power spectrum estimates obtained with our pipeline, which combines neural network-based field reconstruction with optimal quadratic estimation (OQE), with those obtained using the pseudo-$C_\ell$ method~\citep{2001PhRvD..64h3003W}, as implemented in the \texttt{NaMaster} library~\citep{2019MNRAS.484.4127A}. We found that the OQE yields less biased estimates with smaller uncertainties, particularly on large angular scales. However, this analysis relied on the flat-sky approximation and considered only a limited sky fraction.

In this work, we extend our approach to realistic partial-sky observations on the sphere, as expected for the next generation of ground-based experiments. These experiments, which aim to detect primordial B-modes, observe a limited fraction of the sky, making the flat-sky approximation potentially inadequate.

Previous work~\citep{2020ApJ...903..104P}, focused on cleaning CMB maps from foreground contamination, extended the standard U-Net architecture~\citep{2015arXiv150504597R} to the sphere by employing the \textit{DeepSphere} graph-based convolution framework proposed by~\cite{2020arXiv201215000D}. However, this approach was developed only for full-sky analyses. Later,~\cite{2022ApJS..260...13W} proposed a more traditional convolutional neural network (CNN)-based method applicable to both full-sky and partial-sky foreground cleaning. In their approach, \texttt{HEALPix}~\citep{2005ApJ...622..759G} maps are first converted to the NESTED ordering scheme and then rearranged into 12 planar patches of size $\rm N_{\mathrm{side}} \times \rm N_{\mathrm{side}}$, which are subsequently combined into a single two-dimensional map of size $4 \rm N_{\mathrm{side}} \times 3 \rm N_{\mathrm{side}}$ for network training.

While this representation enables the use of standard planar convolutions which reduces the computational cost, the rearrangement breaks the natural continuity and periodicity of the sphere across patch boundaries. This limitation becomes especially relevant when the network is expected to emulate filtering operations, as in our Wiener filter emulation, where the relations between neighboring pixels play a crucial role.

Therefore, we investigate different projections of the observed spherical region onto a tangent plane, quantifying the distortions introduced both in the maps and in the corresponding power spectra. Our goal is to construct a two-dimensional dataset for which CNNs, based on planar convolution operations, remain well suited for the pipeline of Wiener filtering and the subsequent power spectrum computation.  

This paper is organized as follows: In section~\ref{sec:motivacion} we describe the methodology of our pipeline for CMB map processing, Wiener filtering and subsequent OQE power spectrum estimation. In section~\ref{sec:experimental}, we detail the experimental setup adopted to test and validate our methodology, while in section~\ref{sec:archi}, we describe the new implementations of the neural network architecture developed in \texttt{PyTorch}. In section~\ref{sec:results}, we present the results obtained by applying our methodology to realistic sky observations and compare its performance with the pseudo-$C_\ell$ approach implemented with \texttt{NaMaster}. Finally, we summarize our main findings and conclusions in sections~\ref{sec:discussion} and~\ref{sec:conclusion}.

%Even though, the coverage map of the experiment considered could be separated into different patches depeding of the size.   

\section{Methodology}
\label{sec:motivacion}

In this section, we introduce the methodology adopted to compute the Wiener filter (WF) on projected two-dimensional maps and to estimate the power spectrum from the filtered maps. Section~\ref{sec:WF} shows that the WF can be computed in the projected plane without loss of optimality, provided the projection operator satisfies certain conditions. Section~\ref{sec:power} derives the optimal quadratic estimator for bandpowers defined on the sphere from data projected onto the plane. Finally, section~\ref{sec:proj} describes the projections used to map the spherical data onto the plane and selects the one that best preserves the information relevant for our analysis.

\subsection{Wiener Filter}
\label{sec:WF}

%\textcolor{red}{demostrar aprox matematicamente que pasar al plano y volver daría el WF en la esfera, en esa región del cielo. Cómo se puede calcular un error en eso?}

The Wiener filter (WF) is the optimal linear filter for reconstructing Gaussian random fields, such as the CMB, from noisy and masked observations. Its goal is to recover the underlying signal while suppressing the noise contribution present in the data. 
The central result of this section is that, under appropriate conditions on the projection operator $\mathbf{P}$, performing the WF in the projected plane is equivalent to computing it directly on the sphere and then projecting the solution, i.e. $\hat{\mathbf{s}}_{\rm pln} = \mathbf{P}\hat{\mathbf{s}}_{\rm sph}$. We now derive this result and state the conditions under which 
it holds.

In our approach, the data defined on the plane $\mathbf{d}_{\rm{pln}}$ correspond to a projection of the spherical observations onto a tangent plane centered on the observed patch. The data model can therefore be written as:

\begin{equation}
    \mathbf{d}_{\rm{pln}} = \mathbf{P} (\mathbf{R s}_{\rm{sph}} + \mathbf{n}_{\rm{sph}}) = \mathbf{P R s}_{\rm{sph}} + \mathbf{P n}_{\rm{sph}} = \mathbf{P R P}^{\dagger} \mathbf{s}_{\rm{pln}} + \mathbf{n}_{\rm{pln}} = \mathbf{R}_{\rm{eff}} \mathbf{s}_{\rm{pln}} + \mathbf{n}_{\rm{pln}}, 
\label{eq:dato}
\end{equation}
where $\mathbf{s}_{\rm sph}$ and $\mathbf{n}_{\rm sph}$ denote the sky signal and instrumental noise, respectively, defined on the spherical pixelization, and $\mathbf{d}_{\rm pln}$ denotes the observed data projected onto the tangent plane. The instrumental noise is nonzero only in the observed pixels, as determined by the mask. The operator $\mathbf{P}$ maps spherical quantities onto the planar grid, while $\mathbf{R}$ describes the instrumental response to the sky signal, including beam smoothing and the mask. The planar noise is defined as $\mathbf{n}_{\rm pln} = \mathbf{P}\mathbf{n}_{\rm sph}$. The corresponding planar signal is $\mathbf{s}_{\rm pln} = \mathbf{P}\mathbf{s}_{\rm sph}$, so that the effective response is $\mathbf{R}_{\rm eff} = \mathbf{P}\mathbf{R}\mathbf{P}^{\dagger}$.
In this formulation, the problem is entirely expressed in terms of planar quantities.

%comento esta parte:
%where $\mathbf{s}_{\rm sph}$ and $\mathbf{n}_{\rm sph}$ denote the signal and instrumental noise defined on the sphere, respectively. The operator $\mathbf{P}$ denotes the projection operator and $\mathbf{R}$ is the instrumental response operator, including the effect of beam smoothing. 
%\textcolor{magenta}{(falta decir quien es $d_{pln}$, $s_{sph}$ y $n_{sph}$). Además, R incluye el efecto de la mascara? porque el ruido también está afectado por la máscara, y también d plano. Donde se expresa matematicamente el efecto de la mascara? Aclarar, si es necesario.} \textcolor{red}{Belén: historicamente en los papers que presentan como expresar el dato he visto que se pone d = Rs + n, donde n no tiene multiplicado un operador de respuesta instrumental. Yo creo que porque se supone que n es ruido insturmental y en si tiene per se multiplicado por la máscara ya que no hay ruido instrumental donde el instrumento no ve. En cambio s es la señal del cielo y ahí si aparecen los operadores de que pase por el instrumento.}
%In this formulation, the problem is entirely expressed in terms of planar quantities, with an effective response operator defined as $\mathbf{R}_{\rm{eff}} = \mathbf{P R P}^{\dagger}$. 

The WF solution is obtained by minimizing the variance of the residuals between the reconstructed field and the true underlying signal. For Gaussian fields, this solution is equivalent to maximizing the posterior probability of the signal given the observed data:

\begin{equation}
    P(\mathbf{\hat{s}} | \mathbf{d}) \propto \rm{exp} [- \frac{1}{2} (\mathbf{\hat{s}}^{\dagger} \mathbf{S}^{-1} \mathbf{\hat{s}} + (\mathbf{d} - \mathbf{R \hat{s}})^{\dagger} N^{-1} (\mathbf{d}-\mathbf{R \hat{s}}))],
\label{eq:post}
\end{equation}
where, in this case, $\mathbf{d} = \mathbf{d}_{\rm pln}$ denotes the projected data and $\hat{\mathbf{s}} = \hat{\mathbf{s}}_{\rm pln}$ is the Wiener-filtered estimate in the projected plane. Here, $\mathbf{S} = \mathbf{S}_{\rm pln}$ and $\mathbf{N} = \mathbf{N}_{\rm pln}$ denote the signal and noise covariance matrices, respectively, in the planar representation.

The corresponding WF solution~\citep{1995ApJ...449..446Z} is

\begin{equation}
    \mathbf{\hat{s}}_{\rm{pln}} = \frac{\mathbf{S}_{\rm{pln}} \mathbf{R}_{\rm{eff}}^{\dagger}}{\mathbf{R}_{\rm{eff}} \mathbf{S}_{\rm{pln}} \mathbf{R}_{\rm{eff}}^{\dagger} + \mathbf{N}_{\rm{pln}}} \mathbf{d}_{\rm{pln}},
\label{eq:wfeq}
\end{equation}
where the signal and noise covariance matrices in the projected plane are related to their spherical counterparts through the projection operator $\mathbf{P}$:

\begin{equation}
\begin{aligned}
\mathbf{S}_{\rm pln} &= \langle \mathbf{s}_{\rm pln}\mathbf{s}^{\dagger}_{\rm pln} \rangle 
= \langle \mathbf{P} \mathbf{s}_{\rm sph}\mathbf{s}^{\dagger}_{\rm sph} \mathbf{P}^{\dagger} \rangle  
= \mathbf{P}\langle \mathbf{s}_{\rm sph}\mathbf{s}^{\dagger}_{\rm sph} \rangle \mathbf{P}^{\dagger} 
= \mathbf{P}\mathbf{S}_{\rm sph}\mathbf{P}^{\dagger} \\
\mathbf{N}_{\rm{pln}}   &= \mathbf{P} \mathbf{N}_{\rm{sph}} \mathbf{P}^{\dagger}.
\label{eq:pln_sph}  
\end{aligned}
\end{equation}

Substituting Eq.~\eqref{eq:pln_sph} into Eq.~\eqref{eq:wfeq} yields

\begin{equation}
    \mathbf{\hat{s}}_{\rm{pln}} = \frac{\mathbf{P} \mathbf{S}_{\rm{sph}} \mathbf{P}^{\dagger} \mathbf{R}_{\rm{eff}}^{\dagger}}{\mathbf{R}_{\rm{eff}} \mathbf{P} \mathbf{S}_{\rm{sph}} \mathbf{P}^\dagger \mathbf{R}_{\rm{eff}}^{\dagger} + \mathbf{P} \mathbf{N}_{\rm{sph}} \mathbf{P}^{\dagger}} \mathbf{d}_{\rm{pln}} = 
    \mathbf{P} \mathbf{S}_{\rm{sph}} \mathbf{P}^{\dagger} \mathbf{R}_{\rm{eff}}^{\dagger} \mathbf{P} (\mathbf{R} \mathbf{S}_{\rm{sph}} \mathbf{R}^{\dagger}+ \mathbf{N}_{\rm{sph}})^{-1} \mathbf{P}^{\dagger} \mathbf{d}_{\rm{pln}}, 
\label{eq:wfpln}
\end{equation}
where the chosen projection operator should satisfy: 

\begin{equation}
\begin{aligned}    
    \mathbf{P} \mathbf{P}^{\dagger} & = \mathbf{P}^{\dagger} \mathbf{P} = \mathbf{I} \\
    \mathbf{R}_{\rm{eff}} & = \mathbf{P} \mathbf{R} \mathbf{P}^{\dagger} \\
    \mathbf{R}_{\rm{eff}} \mathbf{P} & = \mathbf{P} \mathbf{R} \\
    \mathbf{P}^{\dagger} \mathbf{R}_{\rm{eff}} & = \mathbf{R} \mathbf{P}^{\dagger}.
\label{eq:relations}
\end{aligned}
\end{equation}
Using $\mathbf{R}^{\dagger}_{\rm{eff}} = \mathbf{P} \mathbf{R}^{\dagger} \mathbf{P}^{\dagger}$ and $\mathbf{d}_{\rm{sph}} = \mathbf{P}^{\dagger} \mathbf{d}_{\rm{pln}}$, Eq.~\eqref{eq:wfpln} becomes

\begin{equation}
\begin{aligned}
    \mathbf{\hat{s}}_{{\rm{pln}}} & = 
    \mathbf{P} \mathbf{S}_{\rm{sph}} \mathbf{P}^{\dagger} \mathbf{P} \mathbf{R}^{\dagger} \mathbf{P}^\dagger \mathbf{P} (\mathbf{R} \mathbf{S}_{\rm{sph}} \mathbf{R}^{\dagger}+ \mathbf{N}_{\rm{sph}})^{-1} \mathbf{P}^{\dagger} \mathbf{d}_{\rm{pln}} \\ 
     & = \mathbf{P} \mathbf{S}_{\rm{sph}} \mathbf{R}^{\dagger} (\mathbf{R} \mathbf{S}_{\rm{sph}} \mathbf{R}^{\dagger} + \mathbf{N}_{\rm{sph}})^{-1} \mathbf{d}_{\rm{sph}} \\
     & = \mathbf{P} \mathbf{\hat{s}}_{\rm{sph}}. 
\label{eq:wfpln1}
\end{aligned}
\end{equation}
Therefore, under the assumptions summarized in Eqs.~\eqref{eq:relations}, applying the WF in the projected plane is equivalent to projecting the Wiener-filtered solution obtained on the sphere. Consequently, the Wiener-filtered estimate on a given sky patch can be obtained by performing the filtering in the projected plane and subsequently mapping the result back to the sphere. We validate this equivalence in Appendix~\ref{appx1}, by comparing the WF computed in the projected plane and subsequently mapped back onto the sphere with the WF computed directly on the sphere. This comparison is performed for the simplest case, considering a map without a binary mask and with homogeneous noise.

\subsection{Power spectrum estimation}
\label{sec:power}

In~\cite{1997PhRvD..55.5895T}, a lossless quadratic estimator for the power spectrum was proposed. This estimator is unbiased and its covariance matrix is given by the inverse of the Fisher matrix, $\mathbf{F}^{-1}$. According to the Cramér-Rao inequality, the Fisher matrix determines the smallest error bars with which a set of parameters can be measured from a given dataset. Therefore, an unbiased estimator whose covariance is equal to $\mathbf{F}^{-1}$ achieves the smallest possible error bars and is thus statistically optimal. 

Given a Gaussian-distributed data \(\mathbf{d}\), such as a CMB map, the quadratic estimator of the underlying power spectrum $C_\ell$  follows from the Newton-Raphson maximization of the Gaussian likelihood~\citep{1998PhRvD..57.2117B}:
\begin{equation}
\mathbf{F}_{\ell\ell'}\hat{C}_{\ell'} =\frac{1}{2} \mathbf{d}^{T} \mathbf{C}^{-1} \mathbf{C}_{,\ell} \mathbf{C}^{-1} \mathbf{d}
-b_{\ell},
\label{eq:optimal}
\end{equation}
where $\mathbf{C}$ represents the covariance matrix of the data vector $\mathbf{d}$, $\mathbf{C}_{,\ell}$ is the derivative of the covariance matrix with respect to the power spectrum at multipole $\ell$, $b_{\ell}$ is the noise bias, and $\mathbf{F}$ is the Fisher matrix. More explicitly:
\begin{align}
\mathbf{C} &= \langle \mathbf{d}\mathbf{d}^{T} \rangle
= \mathbf{N} + \sum_{\ell} \mathbf{C}_{,\ell} C_{\ell}, \\
\mathbf{C}_{,\ell} &\equiv \frac{\partial \mathbf{C}}{\partial C_{\ell}}, \\
b_{\ell} &= \frac{1}{2}\mathrm{Tr}\left(\mathbf{C}^{-1} \mathbf{C}_{,\ell}
\mathbf{C}^{-1} \mathbf{N}
\right), \\
\mathbf{F}_{\ell\ell'} &= \frac{1}{2} \mathrm{Tr}\left(\mathbf{C}^{-1}
\mathbf{C}_{,\ell} \mathbf{C}^{-1} \mathbf{C}_{,\ell'} \right).
\label{quad}
\end{align}

Following the notation in~\cite{Seljak:1997wx}, given a set of measurements that consists of signal and noise contribution $\mathbf{d} = \mathbf{R} \mathbf{s} + \mathbf{n}$, the covariance matrix of the data can be written in terms of bandpowers $\Theta_{\ell}$, 
which represent the power spectrum amplitudes averaged over multipole bins:
% (power spectrum amplitudes if binned):
%
\begin{equation}
    \mathbf{C} =\mathbf{RSR}^{T} + \mathbf{N} = \sum_{\ell} \Theta_{\ell} \mathbf{Q}_{\ell} + \mathbf{N},
\label{cov_data}
\end{equation}
where $\mathbf{Q}_{\ell}  = \mathbf{\Pi_{\ell} R} \mathbf{R^{T}} \mathbf{ \Pi_{\ell}}$, and $\mathbf{\Pi}_{\ell}$ denotes the projection operator onto the $\ell$ multipole bin.
Note that $\partial \mathbf{C} / \partial \Theta_\ell = \mathbf{Q}_{\ell}$, so that $\mathbf{Q}_{\ell}$ plays the role of $\mathbf{C}_{,\ell}$ in Eq.~(\ref{eq:optimal}).

For Gaussian fields, the power spectrum fully characterizes the  statistical properties of the data, and the likelihood function  takes the Gaussian form:
%For Gaussian fields, all the information of the data is contained in the likelihood function: 
\begin{equation}
    L (\mathbf{d}|\Theta_{\ell}) = (2 \pi )^{-N/2} \mathrm{det} (\mathbf{C})^{-1/2} \mathrm{exp} \left( -\frac{1}{2} \mathbf{d}^{T} \mathbf{C}^{-1} \mathbf{d}\right), 
\end{equation}
where $\mathbf{C}$ depends on $\Theta_{\ell}$. 

In~\cite{Seljak:1997wx}, a unified approach was proposed to obtain both the optimal image reconstruction (Wiener filter) and the minimum variance power spectrum. Using the quadratic estimator introduced in Eq.~\eqref{eq:optimal}, together with the data covariance matrix defined in Eq.~\eqref{cov_data}, the estimator for the bandpowers can be written as
\begin{equation}
    (\mathbf{F} \hat{\Theta})_{\ell} = \frac{1}{2} \mathbf{d}^{T} \mathbf{C}^{-1} \mathbf{Q}_{\ell} \mathbf{C}^{-1} \mathbf{d} - b_{\ell}.
\end{equation}
Substituting the definition of $\mathbf{Q}_{\ell}$,  rearranging the terms, and using that the WF solution is $\mathbf{\hat{s}} = \mathbf{SR}^{\dagger} \mathbf{C}^{-1} \mathbf{d}$, the minimum-variance power spectrum estimator can be expressed directly in terms of the reconstructed WF field as
\begin{equation}
    (\mathbf{F} \hat{\Theta})_{\ell} = \frac{1}{2} [ \mathbf{\Pi}_{\ell} \mathbf{S}^{-1} \mathbf{\hat{s}}^{\dagger} \mathbf{\hat{s} S}^{-1} \mathbf{\Pi}_{\ell} - b_\ell].
\end{equation}
In this formulation, both the Fisher matrix $\mathbf{F}$ and the noise bias term $b_{\ell}$ can also be rewritten in terms of the Wiener-filtered field. We refer the reader to~\cite{Seljak:1997wx} for the detailed derivation.

The most computationally expensive step is the evaluation of $\mathbf{C}^{-1}$, particularly when the covariance matrix is not diagonal either in configuration space or in Fourier space. In this work, $\mathbf{C}^{-1}$ is obtained through the predictions of the trained neural network. Once $\mathbf{C}^{-1}$ is available, the computation of both the noise bias and the Fisher matrix becomes straightforward.

%la reemplazo - However, once this inverse operation is obtained, in this work through the predictions of the trained neural network models, the computation of both the noise bias and the Fisher matrix becomes straightforward. % no se si se entiende tanto esta oración. 

%HASTA ACA DEBERIA QUEDAR CLARO EL WHOLE POINT DE PORQUE BUSCAR UN WF EFICIENTE Y COMO REPERCUTE EN EL POWER SPECTRUM. porque para estimar el power spectrum, una forma sería hacerlo directamente sobre la data covariance, pero en este caso se demuestra que se reconstruye latent signal field first luego se estima el power spectrum.

% aca tendría que venir la explicación de como calcular la fisher y el bias, porque hasta ahora solo sabemos que están matemáticamente relacionados. 

The neural network therefore enables an efficient implementation 
of the simulation-based optimal quadratic estimator proposed 
in~\cite{2017JCAP...12..009S} and~\cite{2018ApJ...852...97H}, 
whose key idea is to make the estimator computationally practical 
by marginalizing the likelihood over the signal modes around the 
optimal reconstructed field, rather than evaluating it directly. 
These approaches were employed in our previous work for temperature 
maps~\citep{2024JCAP...04..041C} and polarization 
fields~\citep{2025JCAP...05..058C}, where the analysis was carried 
out entirely in the plane under the flat-sky approximation.

In the present work, the power spectrum is defined on the sphere 
while the data processed by the neural network correspond to 
projections onto a tangent plane. We now derive how this mismatch 
impacts the statistical properties of the estimators.

%In~\cite{2017JCAP...12..009S} and~\cite{2018ApJ...852...97H},  efficient simulation-based implementations of the optimal quadratic estimator were presented. The key idea is to make the estimator  computationally practical by marginalizing the likelihood over the signal modes around the optimal reconstructed field, rather than evaluating it directly. These approaches were employed in our previous work for temperature maps~\citep{2024JCAP...04..041C} and polarization fields~\citep{2025JCAP...05..058C}, where the analysis was carried out entirely in the plane under the flat-sky approximation.
%
%In~\cite{2017JCAP...12..009S} and~\cite{2018ApJ...852...97H}, efficient simulation-based implementations of the optimal quadratic estimator were presented, relying on an efficient computation of the WF solution for linear data. The main goal of these works was to reformulate the optimal quadratic estimator in a computationally practical way by first obtaining the optimal reconstructed field, then evaluating the fluctuations around this solution, and finally marginalizing the likelihood over these fluctuations. These approaches were employed in our previous work for temperature maps~\citep{2024JCAP...04..041C} and polarization fields~\citep{2025JCAP...05..058C}. 
%

We determine the most probable spherical bandpowers, $\Theta_{\rm sph}$, given the projected planar measurements, $\mathbf{d}_{\rm pln}$, by maximizing the likelihood $L(\mathbf{d}_{\rm pln}|\Theta_{\rm sph})$ which, under the assumption of a flat prior on $\Theta$, is proportional to the posterior distribution $P(\Theta_{\rm sph}|\mathbf{d}_{\rm pln})$. 

In section~\ref{sec:WF}, we show how the planar data can be expressed in terms of the underlying spherical signal field (Eq.~\ref{eq:dato}). Defining the combined operator $\mathbf{A = P R}$, the data can be written as

\begin{equation}
    \mathbf{d}_{\rm pln} = \mathbf{P} (\mathbf{R} \mathbf{s}_{\rm sph} + \mathbf{n}_{\rm sph}) = \mathbf{P R s}_{\rm sph} + \mathbf{P n}_{\rm sph} = \mathbf{A s}_{\rm sph} + \mathbf{n}_{\rm pln}. 
\label{eq:dato2}
\end{equation}

The covariance matrix of the data is therefore given by

\begin{equation}
    \mathbf{C} = \langle \mathbf{d} \mathbf{d}^{\dagger} \rangle = \mathbf{P R S}_{\rm sph} \mathbf{R}^{\dagger} \mathbf{P}^{\dagger} + \mathbf{N}_{\rm pln} = \mathbf{A S}_{\rm sph} \mathbf{A}^{\dagger} + \mathbf{N}_{\rm pln}.
\end{equation}

The approach proposed in~\cite{2017JCAP...12..009S} consists of marginalizing the full posterior distribution $\mathbf{P}(\mathbf{s},\Theta|\mathbf{d})$ over the latent modes $\mathbf{s}$ around the Wiener-filtered solution $\mathbf{\hat{s}}$. The resulting marginalized posterior can be written as

\begin{equation}
    P(\Theta | \mathbf{d})  = L( \mathbf{d} |\Theta) \propto \rm exp(-\frac{1}{2} [(\mathbf{d}_{\rm pln} - \mathbf{A \hat{s}}_{\rm sph})^{\dagger} \mathbf{N}^{-1} (\mathbf{d}_{\rm pln} - \mathbf{A \hat{s}}_{\rm sph}) + \mathbf{\hat{s}}_{\rm sph}^{\dagger}\mathbf{S}_{\rm sph}^{-1}\mathbf{\hat{s}}_{\rm sph}]).
\label{eq:postlike}
\end{equation}

The next step is to maximize the likelihood with respect to the bandpowers $\Theta$. This is achieved by expanding the log-likelihood to quadratic order around a set of fiducial bandpowers, $\Theta_{\mathrm{fid}}$: 

\begin{equation}
\ln L(\Theta_{\rm fid}+\Delta \Theta)=\ln L(\Theta_{\rm fid})+\sum_\ell \left[\frac{\partial \ln L(\Theta)}{\partial \Theta_\ell} \right]_{\Theta_{\rm fid}}\Delta \Theta_\ell+ \frac{1}{2} \sum_{\ell \ell'}\left[\frac{\partial^2 \ln L(\Theta)}{\partial \Theta_\ell \partial\Theta_{\ell'}}\right]_{\mathbf{\Theta}_{\rm fid}}\Delta \Theta_\ell \Delta \Theta_{\ell'}.
\label{eq:llik}
\end{equation}

To calculate the first derivative of the likelihood in Eq.~\eqref{eq:postlike}, the relation $\mathbf{\hat{s}}_{\rm sph}^{\dagger}\mathbf{S}_{\rm sph}^{-1}\mathbf{\hat{s}}_{\rm sph} = \mathbf{\hat{s}}_{\rm pln}^{\dagger}\mathbf{S}_{\rm pln}^{-1}\mathbf{\hat{s}}_{\rm pln}$ holds considering Eq.~\eqref{eq:pln_sph} and Eq.~\eqref{eq:relations}. Then, the derivative of the second term is: 
\begin{equation}
    \frac{\partial(\mathbf{\hat{s}}_{\rm sph}^{\dagger}\mathbf{S}_{\rm sph}^{-1}\mathbf{\hat{s}}_{\rm sph})}{\partial \Theta_{\rm sph, \ell}} = \frac{\partial(\mathbf{\hat{s}}_{\rm pln}^{\dagger}\mathbf{S}_{\rm pln}^{-1}\mathbf{\hat{s}}_{\rm pln})}{\partial \Theta_{\rm sph,\ell}}. 
\end{equation}
The terms arising from the derivative of $\hat{\mathbf{s}}_{\rm pln}$ cancel out against those arising from the derivative of the first term, which involves $\mathbf{N}^{-1}$ (see Eq.~(4.18) of~\cite{2017JCAP...12..009S} for further details).
Therefore, the only surviving contribution comes from the derivative of the signal covariance matrix 
$\mathbf{S}$:
\begin{equation}
\begin{split}
    \mathbf{\hat{s}}_{\rm pln}^{\dagger}\frac{\partial\mathbf{S}_{\rm pln}^{-1}}{\partial \Theta_{\rm sph,\ell}}\mathbf{\hat{s}}_{\rm pln} & = - \mathbf{\hat{s}}_{\rm pln}^{\dagger} 
    \mathbf{S}_{\rm pln}^{-1}  \frac{\partial \mathbf{S}_{\rm pln}}{\partial \Theta_{\rm sph,\ell}} \mathbf{S}_{\rm pln}^{-1} \mathbf{\hat{s}}_{\rm pln}  =  - \mathbf{\hat{s}}_{\rm pln}^{\dagger} \mathbf{S}_{\rm pln}^{-1} \frac{\partial (\mathbf{P S}_{\rm sph} \mathbf{P}^\dagger)}{\partial \Theta_{\rm sph,\ell}} \mathbf{S}_{\rm pln}^{-1} \mathbf{\hat{s}}_{\rm pln} \\ 
    &=  
    -  \mathbf{\hat{s}}_{\rm pln}^{\dagger} \mathbf{S}_{\rm pln}^{-1} \mathbf{P}\frac{\partial \mathbf{S}_{\rm sph}}{\partial \Theta_{\rm sph,\ell}} \mathbf{P}^\dagger \mathbf{S}_{\rm pln}^{-1}  \mathbf{\hat{s}}_{\rm pln} = - \mathbf{\hat{s}}_{\rm pln}^{\dagger} \mathbf{S}_{\rm pln}^{-1} \mathbf{P} \Pi_\ell \mathbf{P}^\dagger \mathbf{S}_{\rm pln}^{-1} \mathbf{\hat{s}}_{\rm pln},
\end{split}
\label{eq:derivS}
\end{equation}
where $\Pi_\ell \equiv \partial \mathbf{S}_{\rm sph}/\partial \Theta_{\rm sph,\ell}$ is evaluated at the fiducial model. For a linear dependence of $\mathbf{S}_{\rm sph}$ on the bandpowers, this reduces to $\Pi_\ell = \mathbf{S}_{\rm sph}/\Theta_{\rm sph,\ell}$, which isolates the contribution of multipole bin $\ell$ to the total signal covariance $\mathbf{S}_{\rm sph}$.

The projected signal covariance $\mathbf{S}_{\rm pln}$ is naturally  defined in terms of planar Fourier modes $k$, whereas the spherical covariance $\mathbf{S}_{\rm sph}$ is defined in terms of harmonic multipoles $\ell$. The projection operator $\mathbf{P}$ establishes the relation between these two representations. Under the flat-sky approximation, each multipole $\ell$ can be approximately associated with a single Fourier mode $k$. For larger sky fractions, however, this correspondence is no longer one-to-one, and the projection induces a mixing kernel such that a given multipole $\ell$ contributes to several planar modes $k$, as quantified in Appendix~\ref{appx2}.

If the multipole bins are broader than the width of this mixing 
kernel, the last term in Eq.~\eqref{eq:derivS} 
is approximately diagonal in Fourier space, reducing to:
\begin{equation}
    E_\ell = \frac{1}{2} \sum_{k} \frac{\hat{s}_{k}^{2}}{\Theta_{\rm sph, \ell}, S_{\rm pln, k}},
\label{eq:El}
\end{equation}
where $\hat{s}_k$ denotes the Fourier coefficients of the 
Wiener-filtered field in the plane. The mixing kernel width for each projection is quantified in Appendix~\ref{appx2}.

The first derivative of the likelihood can be written as
\begin{equation}
\frac{\partial \ln L(\mathbf{\Theta}) }{\partial \Theta_{\rm sph,\ell}}=E_\ell - b_\ell,  
\label{like_deriv}
\end{equation}
where the noise bias is defined as $b_\ell = E_\ell(\Theta_{\rm fid},\mathbf{\hat{s}})$, since the maximum likelihood solution is obtained by setting the equation above equal to zero. For noise bias estimation, the signal map is a realization of the \textit{fiducial} power spectrum.

Setting the derivative of Eq.~\eqref{eq:llik} with respect to 
$\Delta\Theta$ equal to zero gives:
\begin{equation}
    (\mathbf{F} \Delta \hat{\Theta})_{\ell} = E_{\ell} - b_{\ell}, 
\label{eq:est}
\end{equation}
where the curvature matrix, corresponding to the second derivatives of the log-likelihood with respect to the parameters, is approximated in practice by the Fisher matrix, defined as its ensemble average evaluated around the maximum-likelihood solution. 
For Gaussian-distributed modes, the inverse of the Fisher matrix provides an estimate of the covariance matrix of the parameters $\hat{\Theta}$. The \textit{true} power spectrum is then estimated as $\Theta_{\rm true} = \Theta_{\rm fid} + \Delta \Theta$.

\subsection{Projection}
\label{sec:proj}

The data to be projected consist of the \texttt{HEALPix}~\citep{2005ApJ...622..759G} pixel directions, represented as unit vectors on the sphere. We employ azimuthal projections~\citep{2002A&A...395.1077C}, in which the sphere is mapped onto a plane tangent to a chosen reference point while preserving the azimuthal angle around the projection center.

For a given patch center, defined by the unit vector $\mathbf{\hat{n}}$, a local orthonormal reference frame is constructed on the tangent plane. The normal plane is defined by $\mathbf{\hat{n}}$, while the local north direction is obtained by projecting the celestial north pole onto the tangent plane and normalizing it. The west direction is then defined as $\mathbf{\hat{n}} \times \mathbf{\rm{north}}$, completing a right-handed basis. Each input vector is expressed in this local frame through its angular distance $\theta$ from the patch center and its azimuthal angle $\phi$. The projected coordinates are then obtained as
\begin{equation}
    \rm x = r(\theta)\sin\phi, \qquad
    \rm y = r(\theta)\cos\phi,
\end{equation}
where the function $r(\theta)$ depends on the adopted azimuthal projection. In this work we consider three projections:

\begin{itemize}[noitemsep]
    \item \textbf{Equidistant:} $r(\theta)=\theta$, which preserves the radial distance (angular distance) from the projection center.
    \item \textbf{Gnomonic:} $r(\theta)=\tan\theta$, in which all great circles are mapped to straight lines.
    \item \textbf{Stereographic:} $r(\theta)=2\tan(\theta/2)$, which is a  conformal projection preserving local angles.
\end{itemize}

Each of these projections introduces a different geometric 
distortion when mapping the sphere onto a plane, whose magnitude 
grows with the angular extent of the projected region. For 
sufficiently small sky patches, the curvature of the sphere 
becomes negligible and the induced metric approaches the Euclidean 
metric, so that the Fourier basis provides an accurate 
representation of the projected field. In this work, however, we 
consider sky fractions typical of ground-based CMB experiments 
that extend beyond the strict flat-sky regime.

We therefore select the projection whose induced metric remains 
closest to the Euclidean metric over the angular scales of 
interest, minimizing geometric distortions and mode mixing. 
The latter is particularly important for the binning procedure: 
excessive mode mixing introduces correlations between neighboring 
multipole bins, violating the approximation used to derive 
Eq.~\eqref{eq:El}. Both the geometric distortions and the mode 
mixing kernel are quantified in Appendices~\ref{appx1} 
and~\ref{appx2}.

\section{Experimental setup}
\label{sec:experimental}

\subsection{Sky coverage and noise properties}

To assess the performance of the proposed methodology (including the projection of maps from the sphere onto the plane, Wiener filtering, and power spectrum estimation) in realistic coverage scenarios, we consider hit maps corresponding to two different instruments: the Simons Observatory (SO) and QUBIC.

\begin{figure}
\centering
\includegraphics[width=1.\columnwidth]{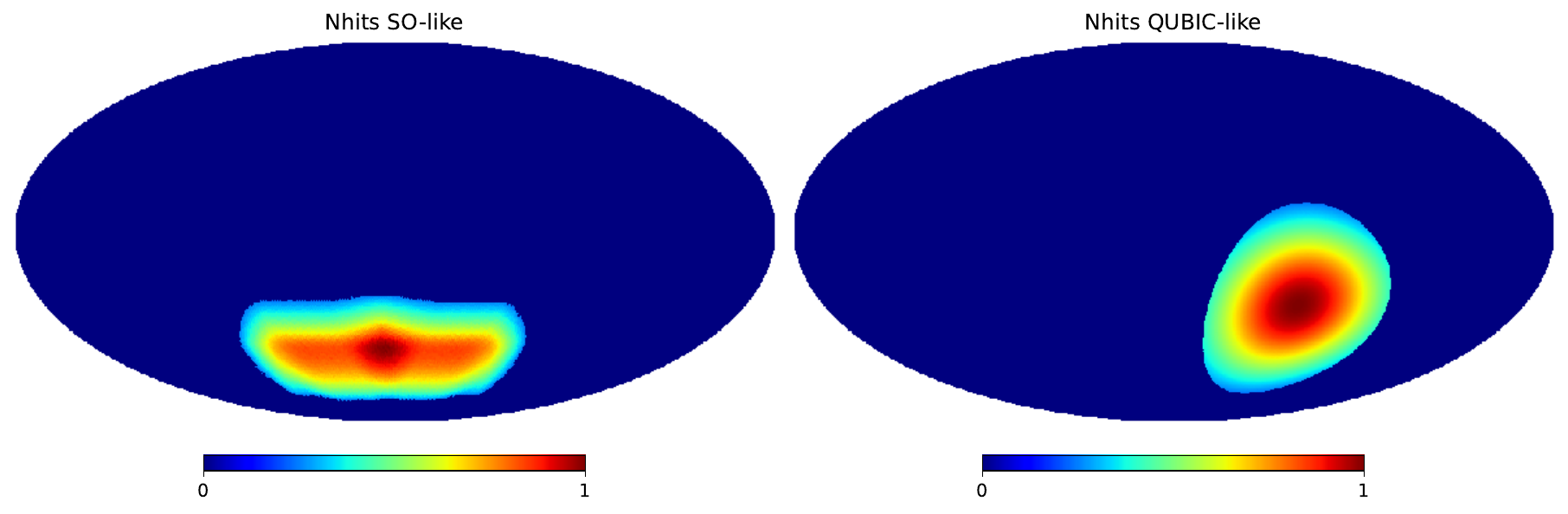}
\caption{Left panel: hit map extracted from SO SAT sky coverage. Right panel: simulated hit map based on QUBIC sky coverage.}
\label{Nhits}
\end{figure}

In this work, we focus on CMB polarization maps with spatially inhomogeneous noise. The noise variance in each pixel is constructed from the corresponding hit maps shown in Figure~\ref{Nhits}. The left panel shows the hit counts obtained for the SO SAT (\textit{Small Aperture Telescope}) sky coverage. The resulting pattern reflects the telescope scanning strategy with the hit count being proportional to the amount of observing time spent on each pixel~\citep{2019JCAP...02..056A}. In the right panel, we consider a simulated radial hit-count pattern with a mild dependence on declination, designed to approximately reproduce the characteristics of the QUBIC hit maps~\citep{2026JCAP...05..032R}.       

Both sky patches result in a sky fraction of $f_{\rm sky} \approx 0.11$, which reaches the limit reported for the SATs~\citep{2019JCAP...02..056A}, 
aiming to search for primordial B-modes. In the case of QUBIC, however, our sky fraction is larger than that reported in~\citep{2022JCAP...04..035M}, allowing us to test the methodology over a more extended sky region.

To simulate the maps on the sphere, we use the \texttt{HEALPix} library~\citep{2005ApJ...622..759G, Zonca2019}, with an angular resolution corresponding to $\rm N_{\rm side}=512$. We adopt a Gaussian beam with an $\mathrm{FWHM}=23^{\prime}$, which is representative of the expected QUBIC beam and lies between the angular resolutions of the SO maps at 93 GHz ($\mathrm{FWHM}=30^{\prime}$) and 145 GHz ($\mathrm{FWHM}=17^{\prime}$). For $\rm N_{\rm side}=512$, the pixel size is approximately $6.8^{\prime}$, resulting in about three pixels across the beam. 

The response operator $R$ applied to the spherical signal $\mathbf{s}_{\rm sph}$ accounts for the instrumental beam smoothing. The inhomogeneous noise is generated from the variance map constructed from the hit maps. The average noise level of this variance map is $2.4\mu\mathrm{K-arcmin}$, which lies between the baseline noise levels expected for the SO maps at 93 GHz ($2.6\mu\mathrm{K-arcmin}$) and 145 GHz ($3.3 \mu\mathrm{K- arcmin}$).

\subsection{Map generation}

Before projecting the polarization maps onto the plane, the $Q$ and $U$ components are rotated to express the polarization field in a basis defined with respect to the center of the considered sky patch. This rotation is required because the $Q$ and $U$ components are defined with respect to the local spherical basis, whose orientation varies across the sky. Specifically, we compute the rotation angle $\psi$ between the local basis at each pixel and the basis associated with the center of the patch, and transform the polarization components according to
\begin{equation}
(Q \pm iU)_{\rm patch} = e^{\mp 2i\psi}(Q \pm iU)_{\rm local},
%(Q \pm iU)_{\rm P} = e^{\mp 2i\psi}(Q \pm iU)_{\rm Q},
\end{equation}
where the subscripts \textit{patch} and \textit{local} denote 
the basis defined at the patch center and the original local 
basis at each pixel, respectively.
%where the subscripts $\rm Q$ and $\rm P$ denote the original local basis and the basis defined at the patch center, respectively.

After this rotation, the angular coordinates on the sphere are projected onto planar coordinates $( \rm x, \rm y)$ using the Equidistant projection, which introduces the smallest distortions among the projections considered in this work, as demonstrated in Appendices~\ref{appx1} and~\ref{appx2}. The projected $Q$ and $U$ maps are then interpolated onto a regular cartesian grid using a cubic-spline interpolation implemented with the \textsc{SciPy} library. We adopt pixel resolutions between approximately $9.5^{\prime}$ and $9.6^{\prime}$ along the $\rm x$ and $\rm y$ directions, which set the dimensions of the resulting planar maps. The adopted planar pixel size, together with the $23^{\prime}$ beam resolution, ensures that the maps remain sufficiently sampled and minimizes interpolation-induced artifacts on the angular scales considered in this work.  Under these conditions, the projection operator satisfies $\mathbf{PP}^{\dagger} = \mathbf{P}^{\dagger} \mathbf{P} \approx \mathbf{I}$.

\begin{figure}
\centering
\includegraphics[width=1.\columnwidth]{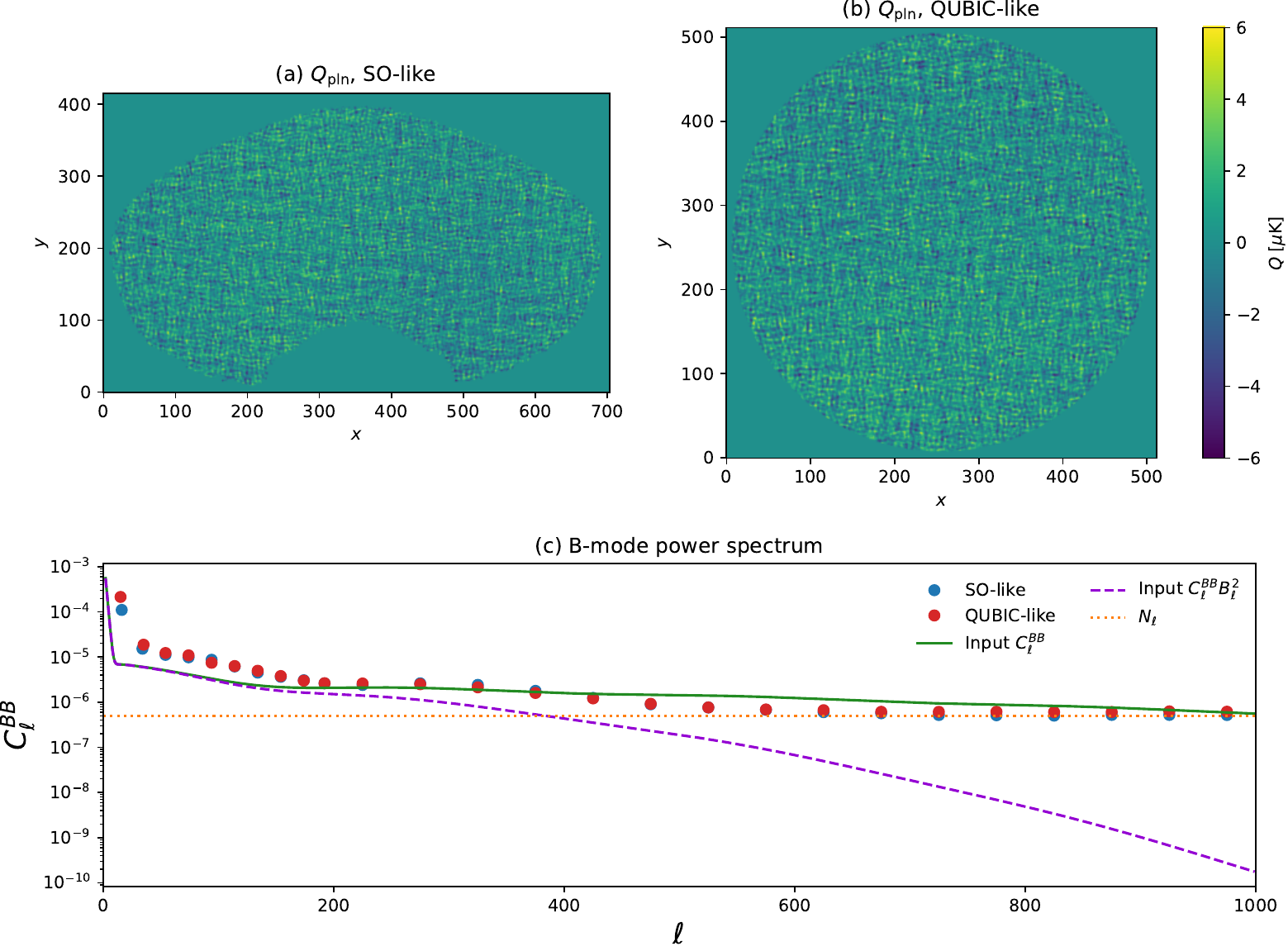}
\caption{Upper panels: projected $Q$ polarization maps for both survey configurations. Lower panel: corresponding $B$-mode power spectra for both configurations, together with the input theoretical spectrum, its beam-convolved counterpart, and the noise level.}
\label{project_qmaps}
\end{figure}

The resulting projected Q maps for both configurations are 
shown in the upper panels of Figure~\ref{project_qmaps}.
For the SO configuration, the adopted pixel size results in a map of $704 \times 416$ pixels, while the QUBIC configuration corresponds to a $512 \times 512$ pixel map. The lower panel shows the corresponding observed $C_\ell^{BB}$ power spectra, obtained after transforming the projected $Q$ and $U$ maps into $E$- and $B$-mode maps. At large angular scales, the measured $B$-mode power is enhanced relative to the theoretical spectrum due to $E$-to-$B$ leakage induced by the incomplete sky coverage, which motivates the Wiener filtering approach described in section~\ref{sec:WF}.

\section{Architecture}
\label{sec:archi}

The neural network proposed in this work to compute the WF at the map level follows the architecture of DeepWiener~\citep{2025JCAP...05..058C}, which was originally developed based on WienerNet~\citep{2019arXiv190505846M}. WienerNet consists of two processing channels: a linear channel that operates exclusively on the CMB map and a nonlinear channel that processes the binary mask, where the outputs of the mask-channel layers are multiplied by the outputs of the linear channel. In our previous work~\citep{2024JCAP...04..041C}, we extended this architecture by introducing an additional nonlinear channel that operates on the pixel variance map, allowing the network to account for inhomogeneous noise.

The architecture adopted here follows the same general structure as DeepWiener, but is implemented in \texttt{PyTorch} rather than \texttt{TensorFlow}. This new implementation provides improved performance compared to the previous \texttt{TensorFlow}-based implementation. 
The network is based on a U-Net architecture~\citep{2015arXiv150504597R}, consisting of an encoder-decoder structure with convolutional layers in the encoder and upsampling followed by convolutional layers in the decoder. In contrast to the DeepWiener architecture, the encoder incorporates residual blocks, dilated convolutions, and batch normalization. Residual blocks introduce shortcut connections that allow the input features to be directly propagated to deeper layers, facilitating the training of the network while preserving information across the encoder. Dilated convolutions enlarge the receptive field without increasing the number of convolutional layers or reducing the spatial resolution, allowing the network to capture correlations over larger angular scales. Batch normalization is applied within the residual blocks to normalize the feature distributions and improve the stability of the training.

Downsampling is performed through average-pooling layers, while the decoder progressively restores the spatial resolution through upsampling followed by convolutional layers. As in a standard U-Net, skip connections link the corresponding encoder and decoder levels, allowing spatial information from earlier layers to be recovered during the reconstruction. In addition, the features extracted from the nonlinear branches are combined with those of the main CMB map branch through element-wise multiplication at different stages of the network. This operation allows the mask and pixel noise variance information to modulate the CMB features according to the observed sky geometry and local noise properties. Circular padding is used in the convolutional layers to account for the boundaries of the planar maps.

The network is fully convolutional and the same architecture can be applied to the different map geometries considered in this work, including the $512\times512$ and $704\times416$ planar maps. The final convolutional layer produces the Wiener-filtered polarization maps at the original spatial resolution.

The modifications introduced in the network architecture, together with the \texttt{PyTorch} implementation, result in improved network performance. As a consequence, the iterative training procedure proposed in~\cite{2025JCAP...05..058C} is no longer necessary. In that approach, the training dataset is updated at each iteration by removing the $E$-mode contribution, allowing the network to progressively focus on the $B$-mode signal. Nevertheless, this iterative procedure remains a valid approach and could be useful when a satisfactory separation between the $E$ and $B$-mode components is not achieved during the initial training. In this work, the $E$- and $B$-mode filtered maps obtained after the initial training stage showed satisfactory agreement with the Wiener-filtered maps computed using the conjugate gradient solver, with cross-correlation coefficients ranging from $0.95$ to $0.99$ over the multipole range $30 < \ell < 700$ for both $E$ and $B$ modes. Therefore, no further iterative training was required.

Once the network is trained, prediction is considerably faster than computing the WF solution using the preconditioned conjugate gradient method. With the new \texttt{PyTorch} implementation, the prediction  time for a single data map is approximately $0.35\,\rm{s}$, compared with approximately $7\,{\rm s}$ for the \texttt{TensorFlow} implementation reported in Appendix~D of~\cite{2025JCAP...05..058C}.

The input to the network consists of the observed $Q_{\rm obs}$ and $U_{\rm obs}$ polarization maps projected onto the plane, which are processed by the linear branch of the network. The inputs to the nonlinear branches are the binary mask resulting from the definition of the rectangular grid (corresponding to the zero-valued regions shown in the upper panels of Figure~\ref{project_qmaps}) and the projected pixel noise variance map. The latter is obtained by estimating the variance at each pixel from 100 noise-only simulations after the spherical-to-planar projection. The network output consists of the Wiener-filtered $Q_{\rm WF}$ and $U_{\rm WF}$ polarization maps.

The loss function minimized during training is the $\chi^2$ associated with the posterior probability given in Eq.~\ref{eq:post}:
\begin{equation}
J_{Q,U} =
\sum_{i}^{N_{\rm pix}}
\frac{\left(Q_{\rm NN} - Q_{\rm obs}\right)^2}{\sigma_i^2}
+
\frac{\left(U_{\rm NN} - U_{\rm obs}\right)^2}{\sigma_i^2}
+
\sum_{\ell}
\frac{E_{\ell,\rm NN}E_{\ell,\rm NN}^*}{C_{\ell}^{EE}}
+
\frac{B_{\ell,\rm NN}B_{\ell,\rm NN}^*}{C_{\ell}^{BB}},
\label{eq:chi2pol}
\end{equation}
where $Q_{\rm NN}$ and $U_{\rm NN}$ denote the network predictions, and $\sigma_i^2$ is the pixel noise variance obtained from the planar projection. The Fourier space terms are evaluated in the $(E,B)$ basis, with $E_{\ell,\rm NN}$ and $B_{\ell,\rm NN}$ denoting the corresponding Fourier space components of the predicted polarization maps. Since the loss function is evaluated on the projected maps, the Fourier space operations are performed on the planar representation of the sky patch.

The projection transforms the spherical noise covariance according to $\mathbf{N}_{\rm pln} = \mathbf{P N}_{\rm sph} \mathbf{P}^{\dagger}$. We approximate $N_{\rm pln}$ as diagonal in pixel space and estimate its diagonal elements from 100 noise-only simulations projected onto the plane. Specifically, $\sigma_i^2$ is computed as the variance of the projected noise realizations at each planar pixel. The cubic-spline interpolation used to create the grid does not introduce additional correlations in the scales of interest. 

Similarly, following Eq.~\eqref{eq:pln_sph}, the planar signal covariance $\mathbf{S}_{\rm pln} = \mathbf{P}\mathbf{S}_{\rm sph}\mathbf{P}^{\dagger}$ is approximated as diagonal in the planar Fourier basis for the signal prior term in the loss function. The corresponding $C_{\ell}^{EE}$ and $C_{\ell}^{BB}$ values are obtained by interpolating the theoretical spherical power spectra onto the Fourier modes of the planar grid.
 %This approximation allows the signal prior to be evaluated efficiently in Fourier space while retaining the scale dependence of the underlying spherical CMB power spectra.

To optimize the training configuration, we use the \texttt{Optuna} package~\citep{2019arXiv190710902A}, which searches for the combination of hyperparameters that minimizes the loss in the validation set. The hyperparameters explored are the number of filters in the first four convolutional levels ($\rm N_{filters}$), the learning rate ($\rm lr$), and the weight decay ($\rm wd$). The number of filters is constrained to increase along the encoder, with the lower bound at each level set by the number of filters in the preceding level. The last two convolutional levels use the same number of filters as the fourth level. The ranges explored for each hyperparameter are summarized in Table~\ref{tab:hyp}. Each trial is trained during 200 epochs using $1000$ training maps and $100$ validation maps.  
\begin{table}
\centering
\label{tab:hyperparameters}
\begin{tabular}{lcc}
\hline
\textbf{Hyperparameter} & \textbf{Range} & \textbf{Sampling} \\
\hline
$\rm N_{\mathrm{filters},0}$ & $8$ -- $32$ & Step = 8 \\
$\rm N_{\mathrm{filters},1}$ & $\rm N_{\mathrm{filters},0}$ -- $64$ & Step = 8 \\
$\rm N_{\mathrm{filters},2}$ & $\rm N_{\mathrm{filters},1}$ -- $128$ & Step = 8 \\
$\rm N_{\mathrm{filters},3}$ & $\rm N_{\mathrm{filters},2}$ -- $192$ & Step = 8 \\
$\rm N_{\mathrm{filters},4}$ & $\rm N_{\mathrm{filters},3}$ & Fixed \\
$\rm N_{\mathrm{filters},5}$ & $\rm N_{\mathrm{filters},3}$ & Fixed \\
$\rm lr$ & $10^{-6}$ -- $10^{-4}$ & Log-uniform \\
$\rm wd$ & $10^{-6}$ -- $10^{-3}$ & Log-uniform \\
\hline
\end{tabular}
\caption{Hyperparameter ranges explored with \texttt{Optuna} for the optimization of the neural network architecture. The number of filters is constrained to increase along the encoder, with the lower bound at each level set by the number of filters in the preceding level. The last two convolutional levels share the number of filters of the fourth level. The sampling strategy for each hyperparameter is indicated in the last column. Each trial is trained for 200 epochs using 1000 training maps and 100 validation maps.}
\label{tab:hyp}
\end{table}

The network is optimized using the Adam optimizer~\citep{2014arXiv1412.6980K}, with $\beta_1=0.5$ and $\beta_2=0.999$. The weight decay parameter controls the strength of the $L_2$ regularization applied by the optimizer. The learning rate is further adjusted during training using a One-Cycle learning-rate scheduler~\citep{2017arXiv170807120S}. For each trial, the initial learning rate selected by \texttt{Optuna} is used as the base learning rate, while the maximum learning rate is set to three times this value.

\section{Results}
\label{sec:results}

\begin{figure}
\centering
\includegraphics[width=1\columnwidth]{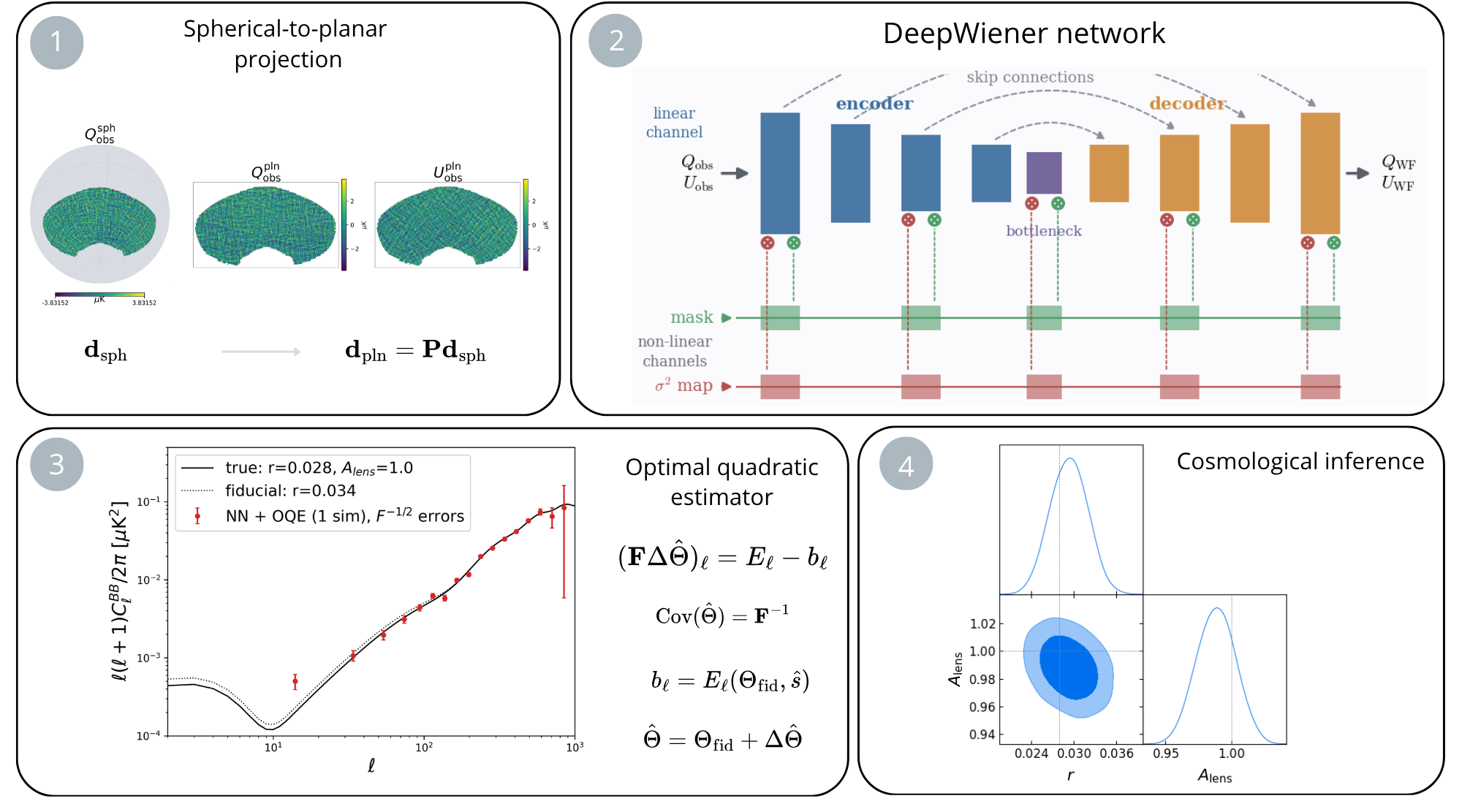}
\caption{Schematic representation of the proposed analysis pipeline, including the spherical-to-planar map projection, Wiener filtering through the neural network, power spectrum estimation using the optimal quadratic estimator, and the subsequent cosmological parameter inference. }
\label{pipeline}
\end{figure}

The goal of the proposed methodology is to estimate the $E$ and $B$-mode power spectrum and compare its performance with the standard pseudo-$C_\ell$ approach, which does not rely on Wiener-filtered maps or an optimal quadratic estimator. An improvement in the power spectrum estimation is expected to translate into tighter constraints on cosmological parameters. Figure~\ref{pipeline} summarizes the complete analysis pipeline, from the spherical-to-planar map projection and Wiener filtering with the neural network to the subsequent optimal quadratic estimation of the power spectra from the Wiener-filtered $Q_{\rm WF}$ and $U_{\rm WF}$ maps. We have made the methodology implemented (projections, neural network, power spectrum and inference) publicly available in a dedicated repository\footnote{\url{https://github.com/Belencostanza/CMBpipeline}}. 

\subsection{Power spectrum estimation}
\label{sec:spectrum}

%\textcolor{red}{Belén: Misma apodización en ambos mapas C1 5º. La más conservativa de todas.}

In this section, we assess the ability of the methodology to recover the underlying polarization power spectrum from noisy, partially observed maps. In particular, we investigate its performance when the input maps are generated from a cosmological model  different from the fiducial one used to train the Wiener filtering network and construct the estimator. We consider both the SO-like and QUBIC-like configurations and compare the recovered bandpowers and their statistical uncertainties with those obtained using the pseudo-$C_\ell$ estimator.

To estimate the power spectrum using Eq.~\eqref{eq:est}, as described in section~\ref{sec:power}, it is necessary to compute the noise bias term, $b_\ell$, which corrects for the noise contribution to the estimator, and the Fisher matrix, $\mathbf{F}_{\ell\ell'}$, which characterizes the covariance between the estimated power spectrum modes. Both quantities are estimated from simulations generated assuming a \textit{fiducial} power spectrum.

The noise bias is computed as $b_\ell = \langle E_\ell(\Theta_{\rm fid},\mathbf{\hat{s}})\rangle$, where $E_\ell$ is defined in Eq.~\eqref{eq:El} and $\mathbf{\hat{s}}$ denotes the Wiener-filtered map predicted by the neural network. For each simulation, the input maps are generated on the sphere, projected onto the tangent plane, and subsequently Wiener-filtered by the trained network.

The Fisher matrix can be interpreted as the response of the estimator at bandpower $\ell$ to a perturbation at bandpower $\ell'$. To estimate this response, each bandpower $\Theta_{\ell'}$ is perturbed independently around the fiducial power spectrum, while all other bandpowers are kept fixed. The corresponding response is then evaluated using finite differences:
\begin{equation}
    F_{\ell \ell'}\Delta \Theta_{\ell'} = E_{\ell}(\Theta_{\rm fid}, \hat{\textbf{s}}_{\ell',s+n})-E_{\ell}(\Theta_{\rm fid}, \hat{\textbf{s}}_{s+n}). 
\label{eq:fisher}
\end{equation}

The perturbations are introduced at the level of the spherical signal realization. Both the fiducial and perturbed maps are subsequently propagated through the complete analysis pipeline, including the spherical-to-planar projection and Wiener filtering with the trained neural network, to obtain the corresponding Wiener-filtered maps.

After the computation of the noise bias and Fisher matrix through the average of several realizations, for both E and B-mode maps, we estimate a new unknown power spectrum, denoted as \textit{true}, using Eq.~\eqref{eq:est} and $ \Theta_{\rm true} = \Theta_{\rm fid} +\Delta \hat{\Theta}$. 

We generate the \textit{fiducial} power spectrum using the cosmological parameters listed in the first column of Table~\ref{tab:cosmo_params}. To construct a different input spectrum, referred to as the \textit{true} power spectrum, we shift a subset of the cosmological parameters by $+1\sigma$ relative to their fiducial values, using the uncertainties reported by Planck~\citep{2020A&A...641A...6P}. This spectrum is treated as unknown by the estimator and is used to assess the ability of the pipeline to recover a cosmology different from the one assumed in the \textit{fiducial} model. The \textit{fiducial} tensor-to-scalar ratio is set to $r_{\rm fid}=0.034$, consistent with the upper limit reported by Planck $+$ BICEP/Keck, while the true value is chosen to be $r_{\rm true}=0.025$.
\begin{table}
\centering
\begin{tabular}{lccc}
\hline
Parameter & \textit{Fiducial} & $\sigma$ & \textit{True} \\
\hline
$H_0$                    & $67.5$              & $0.42$              & $67.92$ \\
$\Omega_b h^2$           & $0.022$             & $0.00015$           & $0.02215$ \\
$\Omega_c h^2$           & $0.122$             & $0.0012$            & $0.1232$ \\
$\tau$                    & $0.060$             & --                   & $0.060$ \\
$n_s$                     & $0.965$             & $0.0042$            & $0.9692$ \\
$A_s$                     & $2.00\times10^{-9}$ & $0.029\times10^{-9}$      & $2.03\times10^{-9}$ \\
$\sum m_\nu,[{\rm eV}]$ & $0.060$             & --                   & $0.060$ \\
$r$                       & $0.034$       & --                   & $0.025$ \\
\hline
\end{tabular}
\caption {Cosmological parameters adopted for the \textit{fiducial} and \textit{true} power spectra. The true cosmology is obtained by shifting  a subset of the parameters by $+1\sigma$ with respect to their fiducial values, using the uncertainties reported by \citep{2020A&A...641A...6P}. The tensor-to-scalar ratio $r$ is set independently: $r_{\rm fid} = 0.034$ and $r_{\rm true} = 0.025$.}

\label{tab:cosmo_params}
\end{table}

\begin{figure}
\centering
\includegraphics[width=1\columnwidth]{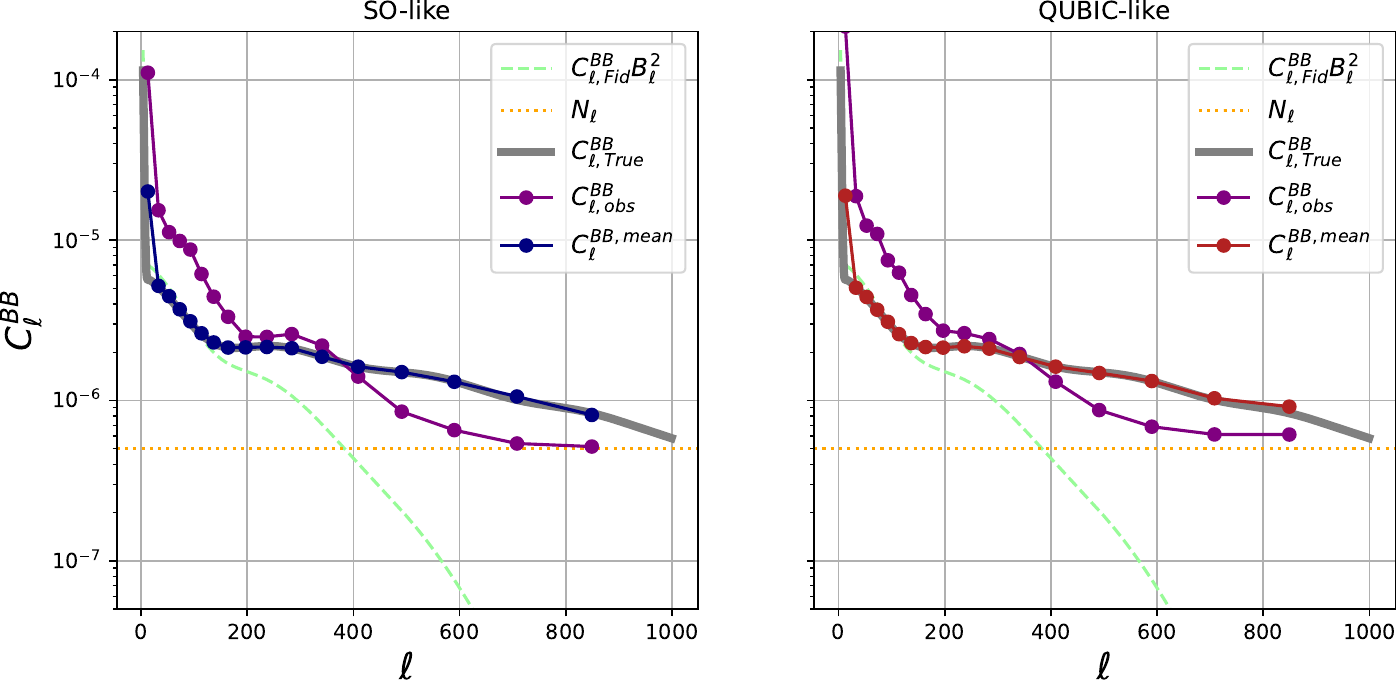}
\caption{ Recovery of the \textit{true} power spectrum for the SO-like (left) and QUBIC-like (right) configurations. The purple curves show the observed power spectrum of a single realization, including the effects of the mask and inhomogeneous noise. The blue and red curves show the mean OQE estimates over 200 independent realizations, together with the true input spectrum (solid grey line). The error on the mean over the 200 realizations is too small to be visible and is therefore not shown.}
\label{fig:est_espec}
\end{figure}

Figure~\ref{fig:est_espec} shows the recovery of the \textit{true} power spectrum for both instrumental configurations tested in this work. The left panel corresponds to the SO-like case. The purple curve shows the observed power spectrum of a single realization, obtained from the projected map including the effects of the mask and inhomogeneous noise. The blue curve shows the mean optimal quadratic estimator (OQE) estimate of the underlying \textit{true} power spectrum, obtained by averaging the estimates from 200 independent realizations. The right panel shows the corresponding results for the QUBIC-like configuration, with the mean OQE estimate shown in red. Despite the significant contribution of noise and masking to the observed power spectra, the OQE allows us to recover the underlying signal power spectrum.

\begin{figure}
\centering
\includegraphics[width=1\columnwidth]{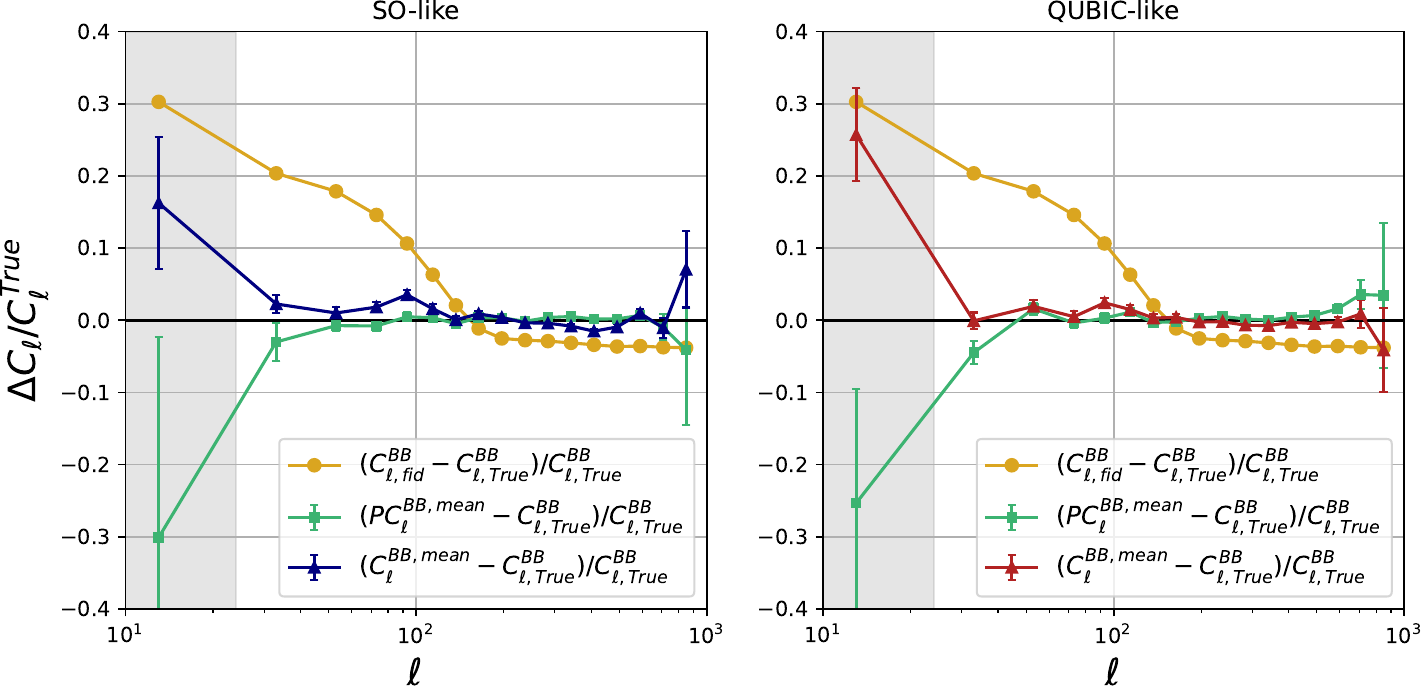}
\caption{Relative differences with respect to the \textit{true} power spectrum for the SO-like (left) and QUBIC-like (right) configurations. The orange curve shows the relative difference between the \textit{fiducial} and \textit{true} spectra. The blue and red curves show the relative difference between the mean OQE estimate over 200 realizations and the \textit{true} spectrum for the SO-like and QUBIC-like configurations, respectively. The light-green curves show the corresponding results obtained with the pseudo-$C_\ell$ estimator using a C1 apodization with $\theta_{\rm apo}=5^\circ$. The grey shaded region indicates the lowest multipole bin which is excluded from the subsequent cosmological parameter inference for both estimators.}
\label{fig:rel_diff}
\end{figure}

Since the assumed \textit{fiducial} cosmology differs from that used to generate the \textit{true} power spectrum, we assess the ability of the estimator to recover an unknown spectrum by computing the relative difference between the estimated and target power spectra, as shown in Figure~\ref{fig:rel_diff}. In the left panel, corresponding to the SO-like configuration, the relative difference between the mean OQE estimate over 200 realizations and the \textit{true} power spectrum (blue curve) fluctuates around zero, indicating that the estimator recovers the unknown spectrum without a significant systematic bias, except for the lowest multipole bin, indicated by a grey shaded region. The right panel shows the corresponding result for the QUBIC-like configuration, where the OQE estimate (red curve) exhibits the similar behavior.

For comparison, the relative difference between the \textit{fiducial} and \textit{true} power spectra is also shown. This difference is nonzero by construction, since the two spectra are generated from different cosmological parameters. At large angular scales, the difference is mainly driven by the tensor contribution, with $r_{\rm true} < r_{\rm fid}$, whereas at intermediate scales it reflects the change in the scalar cosmological parameters adopted for the \textit{true} model.

In addition, we compare our results with the estimation of the power spectrum obtained using the pseudo-$C_\ell$ algorithm implemented in the \texttt{NaMaster} library~\citep{2019MNRAS.484.4127A}. This algorithm, though efficient, does not apply the inverse-covariance weighting $\mathbf{C}^{-1}$ to the data, at the expense of optimality. The effect of the incomplete sky coverage is described by the mode-coupling matrix $M_{\ell\ell'}$, which accounts for the coupling between multipoles induced by the presence of the mask~\citep{Kogut_2003}.

For the pseudo-$C_\ell$ estimator, the noise bias is estimated by computing the pseudo-$C_\ell$ spectra from 100 noise-only realizations generated on the sphere and averaging the resulting spectra. In contrast to our proposed pipeline, the pseudo-$C_\ell$ estimator is applied directly to the spherical maps, without performing the spherical-to-planar projection or assuming a \textit{fiducial} cosmological model. To suppress the $E$-to-$B$ leakage, we use the pure-$B$ formalism, which requires the mask to be apodized so that the window function and its first derivative vanish at the boundary of the observed region. The resulting bandpowers depend on both the apodization scheme and the apodization scale~\citep{2009PhRvD..79l3515G}, which control the trade-off between the effective sky fraction and the suppression of boundary effects.

For the bandpower comparison presented in this section, we adopt the same apodization scheme for both survey configurations: a C1 profile with $\theta_{\rm apo}=5^\circ$. This choice is motivated by the analysis of residual $E$-to-$B$ leakage using E-mode-only simulations presented in Appendix~\ref{appx3}. Among the apodization schemes tested, the C1 profile yields no detectable residual leakage, which ensures that both the window function and its first derivative vanish at the boundary of the observed region, as required by the pure-$B$ formalism. The same apodization profile has been adopted in SO $B$-mode analysis pipelines~\cite{2024A&A...686A..16W, 2026JCAP...04..051A}. In Section~\ref{sec:constraint}, we investigate the impact of the apodization profile and scale on the cosmological parameter constraints obtained with the pseudo-$C_\ell$ estimator.

The green curves in both panels of Figure~\ref{fig:rel_diff} show the relative difference between the pseudo-$C_\ell$ estimate and the \textit{true} power spectrum for the SO-like and QUBIC-like configurations. For both configurations, the recovered bandpowers are generally consistent with an unbiased estimate of the input spectrum, except for the lowest multipole bin, which exhibits a significant deviation. Since both estimators (OQE and pseudo-$C_\ell$) show difficulties in recovering the input power spectrum in this multipole range, we conservatively exclude the first bin indicated by the grey shaded region, from the subsequent cosmological parameter inference. This results in a multipole range spanning $24\leq\ell<927$, with effective multipoles $33\lesssim\ell_b\lesssim849$. In Appendix~\ref{appx3}, where we investigate the choice of apodization scheme for the pseudo-$C_\ell$ estimator, we further examine the poor spectral localization of the lowest multipole bin and its connection to the additional mode coupling introduced by $B$-mode purification.

\begin{figure}
\centering
\includegraphics[width=1\columnwidth]{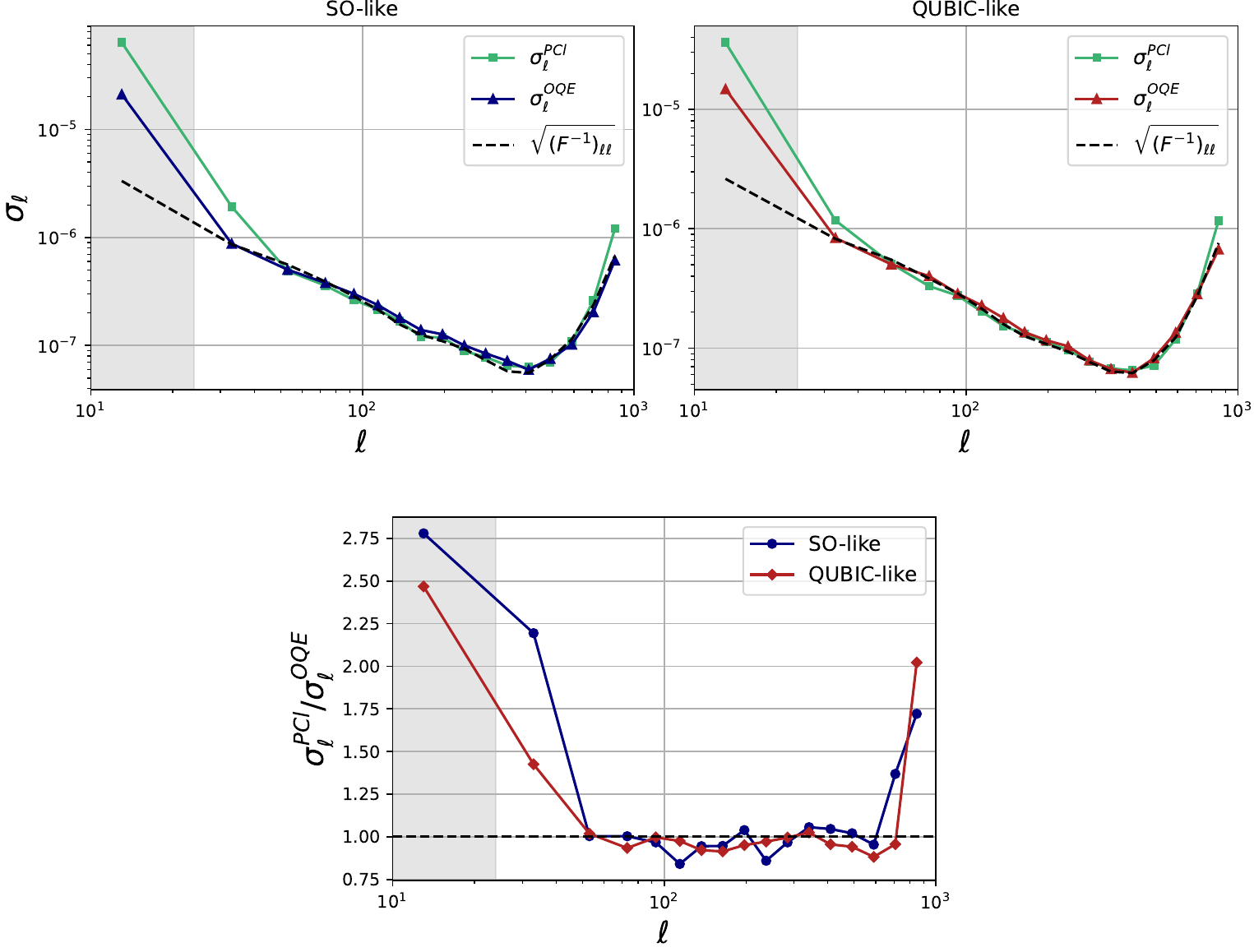}
\caption{Upper panels: uncertainties in the bandpower estimates obtained using the pseudo-$C_\ell$ and OQE methods for the SO-like (left) and QUBIC-like (right) configurations. The dashed black curves show the uncertainties predicted from the inverse Fisher matrix. Lower panel: ratio between the pseudo-$C_\ell$ and OQE uncertainties for the SO-like (blue) and QUBIC-like (red) configurations. Values above unity indicate a reduction in the bandpower uncertainty when using the OQE. The grey shaded region indicates the lowest multipole bin which is excluded from the subsequent cosmological parameter inference for both estimators.}
\label{fig:sigma}
\end{figure}

For a single measurement, the uncertainties in the bandpower estimates obtained using the OQE and pseudo-$C_\ell$ methods are shown in the upper panels of Figure~\ref{fig:sigma} for the SO-like (left) and QUBIC-like (right) configurations.
The dashed black curves represent the uncertainties predicted from the inverse Fisher matrix, $\sqrt{(\mathbf{F}^{-1})_{\ell\ell}}$. These predictions are in good agreement with the standard deviations of the OQE bandpower estimates across the 200 realizations, except for the lowest multipole bin, where the empirical uncertainties exceed the Fisher matrix predictions.

The lower panel shows the ratio between the pseudo-$C_\ell$ and OQE uncertainties, which quantifies the relative statistical precision of the two estimators as a function of scale. For both the SO-like (blue curve) and QUBIC-like (red curve) configurations, the OQE generally achieves smaller uncertainties at low multipoles. However, the comparison in the lowest multipole bin, indicated by the grey shaded region, should be interpreted with caution, as both estimators exhibit significant deviations from the input power spectrum and larger uncertainties than those predicted by the inverse Fisher matrix. This bin is therefore excluded from the subsequent cosmological parameter inference. At intermediate multipoles, the ratio approaches unity, indicating that the pseudo-$C_\ell$ estimator achieves uncertainties comparable to those of the OQE.

However, the standard deviations shown in Figure~\ref{fig:sigma} only account for the variance of individual bandpowers, ignoring correlations between different multipole bins. Since the likelihood 
involves the inverse of the full covariance matrix, these correlations must be taken into account for cosmological parameter inference. To quantify the total information available in the power spectrum for each estimator, we compute the signal-to-noise 
ratio as

\begin{equation}
\left(\frac{S}{N}\right)^2
= \mathbf{C}^{\rm th,\dagger} \mathbf{C}_{\Theta}^{-1} \mathbf{C}^{\rm th},
\end{equation}
where $\mathbf{C}^{\rm th}$ is the binned \textit{true} power spectrum that we aim to recover, and $\mathbf{C}_{\Theta}$ is the bandpower covariance matrix estimated from the 200 realizations used in the previous analysis. In this way, the signal-to-noise ratio accounts not only for the variance of each individual bandpower, but also for the correlations between different multipole bins.

\begin{figure}
\centering
\includegraphics[width=1\columnwidth]{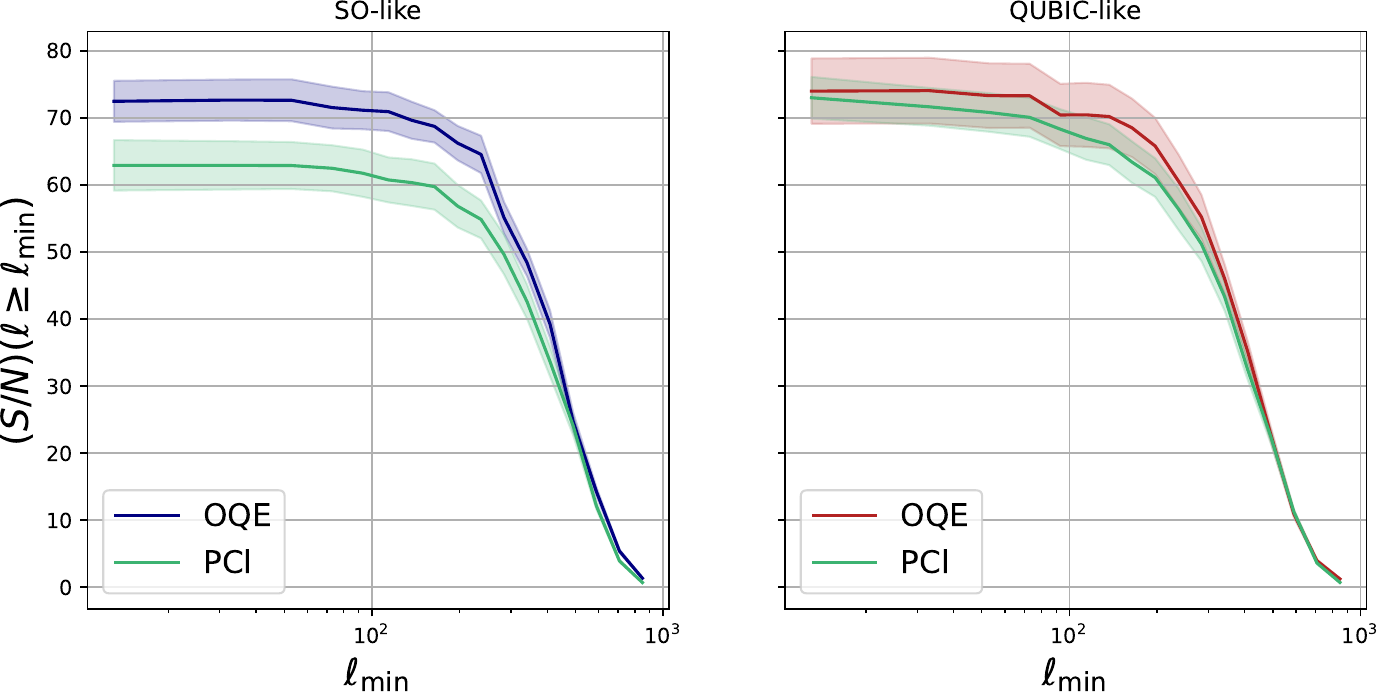}
\caption{Cumulative signal-to-noise $(S/N)(\ell > \ell_{\rm min})$ as a function of the minimum multipole included, obtained with the OQE and pseudo-$C_\ell$ estimators for the SO-like (left) and QUBIC-like (right) configurations. The shaded regions indicate the dispersion over the 200 independent realizations.}
\label{signal_to_noise}
\end{figure}

We present the cumulative signal-to-noise, $(S/N)(\ell>\ell_{\min})$ in Figure~\ref{signal_to_noise}. At each value of $\ell_{\min}$, this quantity measures the cumulative information contained in all multipoles above $\ell_{\min}$, accounting for the full bandpower covariance matrix. This representation therefore allows us to assess how the information content evolves as the lowest multipoles are progressively excluded from the analysis.

The left panel shows the results for the SO-like configuration. The OQE (blue curve) consistently yields a higher cumulative signal-to-noise than the pseudo-$C_\ell$ estimator (green curve). Considering the full multipole range, the OQE reaches $S/N\sim74$, compared with $S/N\sim63$ for the pseudo-$C_\ell$ estimator, corresponding to an improvement of approximately $17\%$. In the QUBIC-like configuration, shown in the right panel, the difference between the two estimators is considerably smaller: the OQE (red curve) provides an improvement of approximately $2\%$ over the pseudo-$C_\ell$ estimator when the full multipole range is considered.

Although sampling effects may affect the pipeline performance, the OQE reaches comparable signal-to-noise values in the two configurations. Note that the circular QUBIC-like patch is projected onto a $512\times512$ grid, whereas the SO-like 
region results in a $704\times416$ grid. 

In contrast, the pseudo-$C_\ell$ estimator achieves a higher cumulative signal-to-noise in the QUBIC-like configuration than in the SO-like configuration. Although both masks are apodized using the same profile and angular scale, the more complex boundary geometry of the SO-like mask may affect the spatial distribution of the apodization weights and their derivatives.

%In contrast, the pseudo-$C_\ell$ estimator exhibits a stronger dependence on the survey geometry, since the SO-like configuration includes a realistic survey boundary and a hit count pattern derived from the scanning strategy, whereas the QUBIC-like configuration represents a more idealized case, with a circular boundary and an approximately radial inhomogeneous noise pattern. The more complex geometry of the SO-like mask enhances mode coupling and consequently reduces the information recovered by the pseudo-$C_\ell$ estimator relative to the OQE.

The covariance matrix for each method is estimated from a finite number of simulations (200 realizations). The 200 realizations are divided into 20 groups of 10 realizations, and the covariance matrix and cumulative signal-to-noise are recomputed after removing one group at a time. The dispersion among the resulting estimates at each $\ell_{\min}$ is then used to estimate the uncertainty in the cumulative signal-to-noise.

\subsection{Parameter constraints}
\label{sec:constraint}

The ultimate goal of a typical CMB analysis pipeline is to constrain the cosmological parameters underlying the observed sky. Since these parameters are unknown, they can be inferred from the estimated power spectra by evaluating the posterior probability
$P(\boldsymbol{\beta}\mid C_{\ell}^{\rm data})$,
where $\boldsymbol{\beta}$ denotes the set of cosmological parameters and $C_{\ell}^{\rm data} = \Theta^{\rm data}_\ell$ represents the binned power spectrum estimated from the observed maps. In our analysis, $C_{\ell}^{\rm data}$ is obtained either with the proposed Wiener filtering and optimal quadratic estimation pipeline or with the pseudo-$C_\ell$ approach, allowing us to compare the resulting cosmological constraints.

Assuming a Gaussian likelihood for the estimated bandpowers, the agreement between the data and a theoretical model characterized by the cosmological parameters $\boldsymbol{\beta}$ is quantified through the $\chi^2$ function:

\begin{equation}
\chi^{2}(\boldsymbol{\beta}) =
\left[C^{\rm data}_\ell-C^{\rm th}_\ell(\boldsymbol{\beta})\right]^\dagger
\mathbf{C}_{\Theta}^{-1}
\left[C^{\rm data}_\ell-C^{\rm th}_\ell(\boldsymbol{\beta})\right].
\end{equation}

Here, $\mathbf{C}_{\Theta}$ denotes the covariance matrix of the estimated bandpowers, computed from 200 independent simulations as described in the previous section, while $C^{\rm th}_\ell(\boldsymbol{\beta}) = \Theta^{th}_\ell(\boldsymbol{\beta})$ represents the binned theoretical power spectrum predicted for a given set of cosmological parameters $\boldsymbol{\beta}$. The likelihood is then evaluated as a function of the cosmological parameters and, together with the adopted priors, is used to obtain their posterior distributions.

In this work, we are primarily interested in constraining the tensor-to-scalar ratio $r$, which parameterizes the amplitude of the primordial B-mode signal. Therefore, while the remaining cosmological parameters are kept fixed, we vary $r$ together with the lensing amplitude $A_L$, which was fixed to its standard value, $A_L=1$, in the previous analysis. Then, in this case, $\boldsymbol{\beta} = (r, A_L)$ and the theoretical B-mode power spectrum is modeled as:
\begin{equation}
C_{\ell}^{BB,\rm th}(r,A_L)
=
r\,C_{\ell}^{BB,\rm prim}(r=1)
+
A_L\,C_{\ell}^{BB,\rm lens}(r=0,A_L=1), 
\label{theory}
\end{equation}
where $C_{\ell}^{BB,\rm prim}(r=1)$ and $C_{\ell}^{BB,\rm lens}(r=0,A_L=1)$ represent the primordial and lensing B-mode templates, respectively, calculated with the \texttt{CAMB} library~\citep{2011ascl.soft02026L}. This parameterization allows us to independently vary the amplitudes of the primordial and lensing contributions to the total B-mode power spectrum.

The Fisher matrix in parameter space is related to the Fisher 
matrix of the binned power spectrum through the Jacobian 
transformation:
%Before estimating the posterior distribution of the cosmological parameters, we relate the Fisher matrix in parameter space to the Fisher matrix of the binned power spectrum through the Jacobian transformation:
%
\begin{align}
    \mathbf{F}^{\beta} & = J^{T} \mathbf{F}^{\Theta} J, \\
    J_{\ell i} & = \frac{\partial \Theta_{\ell}}{\partial \beta_i},
\end{align}
with $\Theta_\ell$ denoting the binned power spectrum and $\beta_i$ the cosmological parameters considered in the analysis. The parameter covariance matrix is then estimated as the inverse of the Fisher matrix, with the diagonal terms giving the variances and the off-diagonal terms the 
parameter correlations. According to the power spectrum model introduced in Eq.~\eqref{theory}, the derivative of the bandpowers with respect to $r$ corresponds to the binned primordial B-mode power spectrum, whereas the derivative with respect to $A_L$ corresponds to the binned lensing B-mode power spectrum.

For each estimator, the bandpower covariance matrix is computed from simulations generated assuming the fiducial cosmology introduced in Table~\ref{tab:cosmo_params}. In contrast to the previous section, where we investigated the recovery of a power spectrum generated from a different cosmological model, here we adopt the fiducial covariance matrix to evaluate the expected parameter uncertainties. This covariance matrix is kept fixed throughout the parameter inference, including when analyzing realizations generated from cosmologies displaced from the fiducial model. The corresponding bandpower Fisher matrix is approximated by the inverse of this covariance matrix, $\mathbf{F}^{\Theta}\simeq\mathbf{C}_{\Theta,\mathrm{fid}}^{-1}$.

Table~\ref{tab:err} summarizes the resulting marginalized uncertainties, $\sigma_i = \sqrt{[(\mathbf{F}^{\beta})^{-1}]_{ii}}$, on $r$ and $A_L$, together with their correlation coefficient, for the OQE and pseudo-$C\ell$ estimators in both the SO-like and QUBIC-like configurations. The bandpowers are computed using a binning scheme with $\Delta\ell = \max(0.2\,\ell,20)$ spanning $4\leq\ell<1113$. Following the validation of the recovered bandpowers presented in the previous section and the discussion in Appendix~\ref{appx3}, we conservatively restrict the parameter inference to the 16 bandpowers within $24\leq\ell<927$, corresponding to effective multipoles $33\lesssim\ell\lesssim849$. The same multipole range is adopted for both estimators and therefore we assess how the accuracy and precision of the reconstructed power spectra translate into cosmological parameter constraints.

The exclusion of the lowest multipole bin is also motivated by observational considerations. Previous SO forecasts for primordial $B$-mode measurements restrict the analysis to the multipole range $30\leq\ell\leq300$, assuming that larger angular scales are significantly affected by atmospheric noise and data filtering, while smaller angular scales contain a negligible contribution from primordial $B$-modes~\cite{2024A&A...686A..16W}. In this work, we extend the analysis towards higher multipoles to exploit the information contained in the lensing $B$-mode power spectrum and jointly constrain $r$ and $A_L$.

For the pseudo-$C_\ell$ estimator, we consider C1 apodizations of $5^\circ$ and $10^\circ$ in both observational configurations. The latter follows the apodization scheme adopted in previous SO analyses~\cite{2024A&A...686A..16W,2026JCAP...04..051A}, while the former allows us to investigate the potential gain in statistical sensitivity associated with retaining a larger effective sky fraction. Defining the effective sky fraction as $f_{\rm sky}^{\rm eff}=\langle w\rangle^2/\langle w^2\rangle$, where $w$ is the apodized mask and the averages are taken over the full sky, we obtain $f_{\rm sky}^{\rm eff}=9.74\%$ and $8.56\%$ for the SO-like configuration, and $10.63\%$ and $9.62\%$ for the QUBIC-like configuration, for the $5^\circ$ and $10^\circ$ apodizations, respectively. Furthermore, our analysis assumes that the statistical properties of the instrumental noise are accurately described by the adopted noise model. The optimal choice of apodization in a realistic observational scenario may therefore also depend on its robustness to uncertainties in the noise model.

As shown in Table~\ref{tab:err}, the OQE provides tighter constraints on both cosmological parameters than the pseudo-$C_\ell$ estimator, regardless of the observational configuration and the adopted apodization scale. For the SO-like configuration, the OQE reduces the marginalized uncertainties on $r$ and $A_L$ by approximately $13\%$ and $9\%$, respectively, relative to the pseudo-$C_\ell$ estimator with a C1 apodization of $5^\circ$, and by $12\%$ and $11\%$ relative to the $10^\circ$ apodization. For the QUBIC-like configuration, the corresponding improvements are approximately $6\%$ and $8\%$ for the $5^\circ$ apodization, and $7\%$ and $11\%$ for the $10^\circ$ apodization.

Although the C1 apodization of $10^\circ$ reduces the effective sky fraction relative to that of $5^\circ$ by approximately $12\%$ and $10\%$ for the SO-like and QUBIC-like configurations, respectively, the resulting marginalized parameter uncertainties differ by less than $4\%$ between the two apodization scales. This indicates that, within the multipole range considered, the loss of effective sky coverage associated with the larger apodization scale does not substantially degrade the statistical sensitivity of the pseudo-$C_\ell$ estimator. The improvement achieved by the OQE is therefore robust to the choice of C1 apodization scale within the configurations investigated in this work. In all cases, the two parameters exhibit a moderate negative correlation, with correlation coefficients ranging from approximately $-0.21$ to $-0.35$.

\begin{table}
\centering
\begin{tabular}{lllccc}
\hline
Configuration & Estimator & Apodization & $\sigma_r$ & $\sigma_{A_L}$ & $\rho(r,A_L)$ \\
\hline
SO-like    & OQE             & --            & 0.00285 & 0.0154 & -0.23 \\
           & pseudo-$C_\ell$ & C1 $5^\circ$  & 0.00328 & 0.0170 & -0.27 \\
           & pseudo-$C_\ell$ & C1 $10^\circ$ & 0.00323 & 0.0174 & -0.22 \\
\hline
QUBIC-like & OQE             & --            & 0.00298 & 0.0155 & -0.36 \\
           & pseudo-$C_\ell$ & C1 $5^\circ$  & 0.00318 & 0.0168 & -0.32 \\
           & pseudo-$C_\ell$ & C1 $10^\circ$ & 0.00319 & 0.0174 & -0.32 \\
\hline
\end{tabular}
\caption{Marginalized uncertainties on $r$ and $A_L$, together with their correlation coefficient, obtained from the Fisher matrix analysis using the bandpower covariance matrices estimated from simulations. The analysis includes 16 bandpowers spanning $24\leq\ell<927$ for both the OQE and pseudo-$C_\ell$ estimators. The pseudo-$C_\ell$ masks are apodized using the C1 profile with the indicated angular scales.}
\label{tab:err}
\end{table}

In a realistic scenario, the observation consists of a CMB map whose underlying power spectrum and cosmological parameters are unknown and may differ from the fiducial cosmology assumed. Since the optimal quadratic estimator is derived as a local expansion around the fiducial bandpowers, its accuracy may degrade if the fiducial model is sufficiently far from the true spectrum. In that case, the procedure should be applied iteratively: the spectrum recovered in one iteration can be used to define an updated fiducial model, and the estimation can then be repeated until convergence.

To quantify how far the target cosmology lies from the fiducial one, parameter displacements should be considered relative to their statistical uncertainties and their covariance. As shown in Table~\ref{tab:err}, $r$ and $A_L$ are moderately anti-correlated. Consequently, a positive displacement in $r$ can be partially compensated by a negative displacement in $A_L$, and vice versa, along the degeneracy direction of the joint parameter constraints. 

Since the fiducial value $r_{\rm fid}=0.034$ is chosen close to the current observational upper bound, we restrict the displaced cosmologies to $r_{\rm true}<r_{\rm fid}$. Conversely, although the standard expectation is $A_L=1$, observational estimates of the phenomenological lensing-amplitude parameter may fluctuate either below or above unity. Moreover, since $r$ and $A_L$ are negatively correlated in our Fisher analysis, decreasing $r$ while increasing $A_L$ approximately follows the degeneracy direction of the joint constraints. 

We therefore consider two test cosmologies with $r_{\rm true}=0.031$, corresponding to a displacement of approximately one standard deviation from the fiducial value. In the first case, we set $A_{L,\rm true}=1.015$, producing a displacement approximately along the direction of degeneracy. In the second case, we adopt $A_{L,\rm true}=0.985$, such that both parameters decrease relative to their fiducial values, probing a direction transverse to the degeneracy. The shifts in $A_L$ are also approximately one standard deviation, based on the OQE uncertainties for the SO-like configuration. These two cases allow us to investigate the accuracy of the quadratic estimator when the underlying cosmology differs from the fiducial model, considering displacements both along and transverse to the parameter degeneracy.

In the following, we focus on the SO-like configuration to compare the performance of the OQE and pseudo-$C_\ell$ estimators through a full likelihood analysis. With its realistic hits-based noise distribution and rectangular survey footprint, this configuration is more representative of current ground-based CMB surveys. Moreover, as shown in Table~\ref{tab:err}, the relative improvement in cosmological parameter constraints achieved by the OQE over the pseudo-$C_\ell$ estimator is more pronounced in the SO-like configuration than in the QUBIC-like case. %The QUBIC-like configuration shows the same qualitative behaviour, with the OQE yielding smaller uncertainties on both parameters, although with a smaller advantage in $r$ (Table~\ref{tab:err}).

To infer the cosmological parameters from the observed power spectrum, $C_\ell^{\rm data}$, estimated using the OQE and pseudo-$C_\ell$ methods, we employ the \texttt{Cobaya} framework~\citep{2021JCAP...05..057T, 2019ascl.soft10019T} to sample the posterior distributions using Markov Chain Monte Carlo (MCMC). The main computational bottleneck of parameter inference is typically the repeated evaluation of the theoretical CMB spectra with \texttt{CAMB}.
However, with our parameterization of $C_\ell^{\rm th}(\boldsymbol{\beta})$, \texttt{CAMB} needs to be evaluated only once to construct the required spectral templates. The subsequent evaluation of the likelihood is therefore inexpensive, making it computationally feasible to perform independent parameter inference to an ensemble of 200 realizations and directly test for systematic offsets in the recovered parameters.  

\begin{figure*}
    \centering

    \begin{subfigure}[t]{0.49\textwidth}
        \centering
        \includegraphics[width=\textwidth]{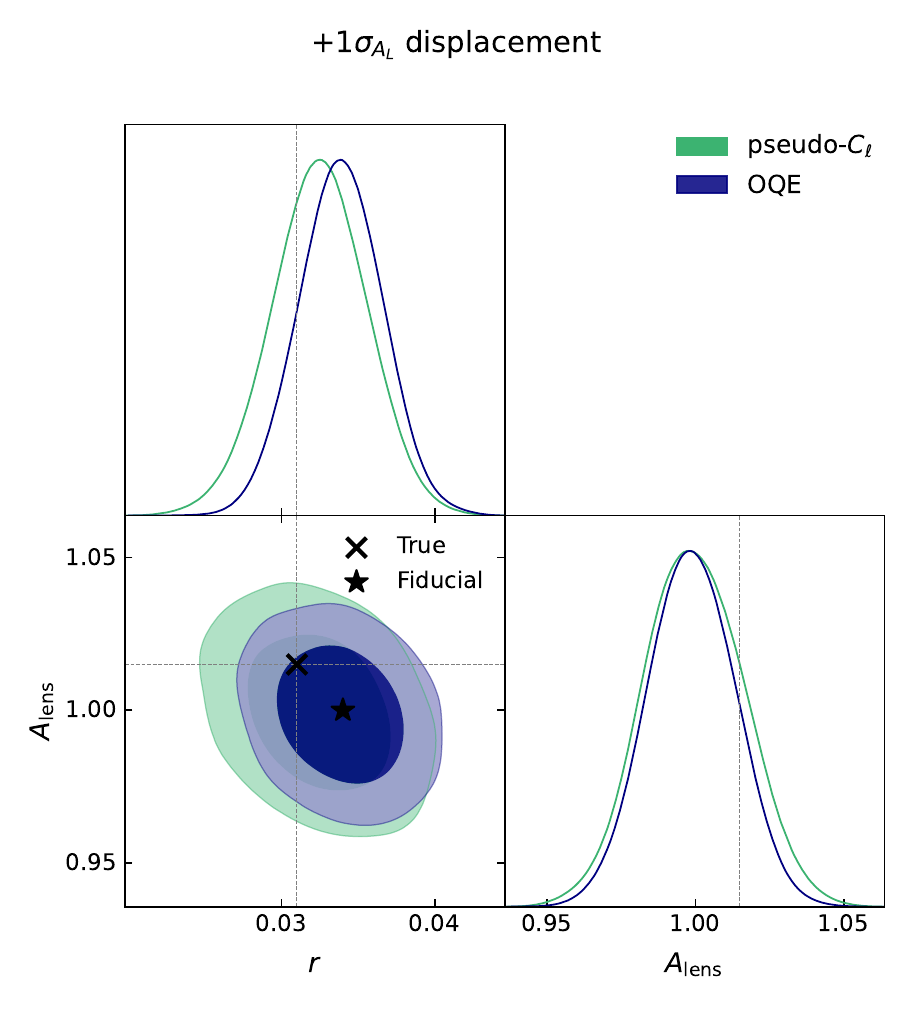}
        \caption{Displacement approximately along the degeneracy direction.}
        \label{fig:posterior_1sigma}
    \end{subfigure}
    \hfill
    \begin{subfigure}[t]{0.49\textwidth}
        \centering
        \includegraphics[width=\textwidth]{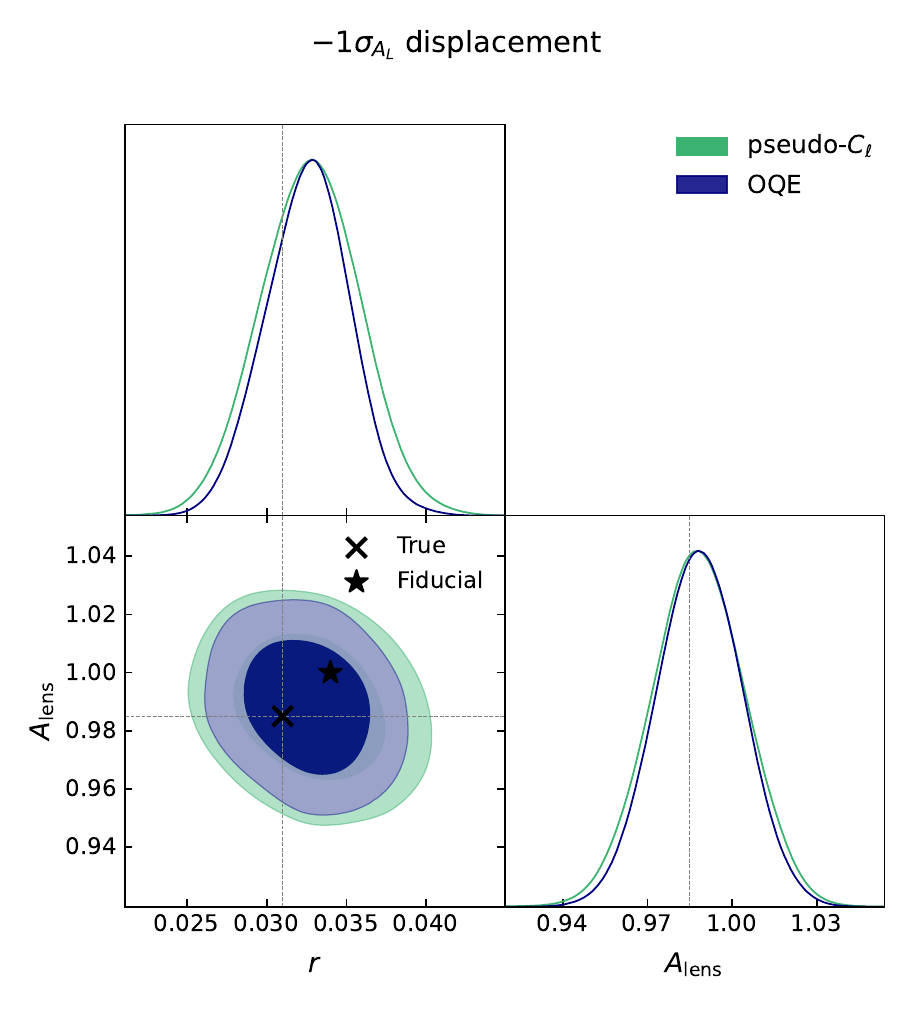}
        \caption{Displacement approximately transverse to the degeneracy direction.}
        \label{fig:posterior_transverse}
    \end{subfigure}

    \caption{
    Joint posterior distributions of $r$ and $A_L$ obtained with the
    OQE and pseudo-$C_\ell$ estimators for a single realization of
    the SO-like configuration.
    The left panel corresponds to the cosmology with
    $r_{\rm true}=0.031$ and $A_{L,\rm true}=1.015$,
    displaced approximately along the parameter degeneracy direction.
    The right panel corresponds to
    $r_{\rm true}=0.031$ and $A_{L,\rm true}=0.985$,
    probing a direction approximately transverse to the degeneracy.
    Both cosmologies differ from the fiducial model by approximately
    one standard deviation in each parameter.
    }
    \label{fig:posterior_displacements}
\end{figure*}

Figure~\ref{fig:posterior_displacements} presents the posterior distributions obtained from a single realization of the ensemble. The left panel corresponds to the cosmology with $r_{\rm true}=0.031$ and $A_{L,\rm true}=1.015$, displaced approximately along the degeneracy direction from the fiducial model. The right panel shows the cosmology with $r_{\rm true}=0.031$ and $A_{L,\rm true}=0.985$, corresponding to a displacement approximately transverse to the degeneracy direction. 
In both cases, the anti-correlation between $r$ and $A_L$ is visible in the joint posterior distributions. The constraints obtained with the OQE (blue contours) are tighter than those obtained with the pseudo-$C_\ell$ estimator (green contours), using a C1 $10^\circ$ apodization scale.

For this particular realization, both estimators recover posterior distributions consistent with the input cosmological parameters within the statistical uncertainties, for displacements both along and transverse to the degeneracy direction. To determine whether this agreement persists across independent realizations and to assess potential systematic biases in the recovered parameters, we extend the analysis to the full ensemble of 200 realizations. The resulting ensemble statistics are summarized in Tables~\ref{tab:param_recovery_ensemble_plus} and~\ref{tab:param_recovery_ensemble_minus}.

The third and fourth columns of Table~\ref{tab:param_recovery_ensemble_plus} and Table~\ref{tab:param_recovery_ensemble_minus} report the ensemble averages of the posterior means, $\langle\boldsymbol{\beta}\rangle$, and posterior standard deviations, $\langle\sigma_{\boldsymbol{\beta}}\rangle$, for both parameters. The residual bias quantifies the displacement of the ensemble-averaged posterior mean from the target value in units of the typical statistical uncertainty. 

Table~\ref{tab:param_recovery_ensemble_plus} corresponds to a cosmology with $r_{\rm true}<r_{\rm fid}$ and $A_{L,\rm true}>A_{L,\rm fid}$. For the OQE, the recovered parameters exhibit a positive normalized bias in $r$, $b_r/\langle\sigma_r\rangle=+0.14$, and a negative normalized bias in $A_L$, $b_{A_L}/\langle\sigma_{A_L}\rangle=-0.30$. In contrast, Table~\ref{tab:param_recovery_ensemble_minus} corresponds to a cosmology in which both parameters lie below their fiducial values, $r_{\rm true}<r_{\rm fid}$ and $A_{L,\rm true}<A_{L,\rm fid}$.
In this case, the recovered parameters exhibit positive normalized 
biases in both $r$ and $A_L$, with $b_r/\langle\sigma_r\rangle=+0.18$ 
and $b_{A_L}/\langle\sigma_{A_L}\rangle=+0.23$.

In either case, the recovered parameters are slightly biased toward the fiducial cosmology, consistent with a residual dependence of the OQE on the assumed fiducial power spectrum. Nevertheless, the normalized biases remain below $0.3$, indicating that the residual shifts are small compared to the statistical uncertainties of a single realization.

To investigate whether these residual shifts are associated with the choice of fiducial cosmology, we perform one iteration of the OQE, updating the fiducial parameters using the ensemble-averaged posterior means obtained from the initial estimation, $r_{\rm fid}^{(1)}=\langle r\rangle^{(0)}$ and $A_{L,\rm fid}^{(1)}=\langle A_L\rangle^{(0)}$. The power spectrum estimation and subsequent parameter inference are then repeated using the updated fiducial model.

\begin{table}
\centering
\small
\setlength{\tabcolsep}{6pt}
\begin{tabular}{llcccc}
\hline
Method &
Parameter &
$\beta_{\rm true}$ &
$\langle\beta\rangle$ &
$\langle\sigma_\beta\rangle$ &
$b_\beta/\langle\sigma_\beta\rangle$ \\
\hline

OQE
& $r$
& 0.031
& $0.03140 \pm 0.00019$
& $0.00272 \pm 2.76\times10^{-6}$
& $+0.146$ \\

& $A_L$
& 1.015
& $1.01048 \pm 0.00108$
& $0.01475 \pm 1.56\times10^{-5}$
& $-0.306$ \\

\hline

pseudo-$C_\ell$ (C1 $10^\circ$)
& $r$
& 0.031
& $0.03031 \pm 0.00023$
& $0.00308 \pm 3.30\times10^{-6}$
& $-0.225$ \\

& $A_L$
& 1.015
& $1.01776 \pm 0.00131$
& $0.01660 \pm 1.75\times10^{-5}$
& $+0.166$ \\

\hline
\end{tabular}

\caption{
Parameter recovery over 200 independent CMB and noise realizations
for the SO-like configuration, with input parameters
$r_{\rm true}=0.031$ and $A_{L,\rm true}=1.015$, displaced
approximately along the parameter degeneracy direction.
Results are shown for the OQE and pseudo-$C_\ell$ estimators,
adopting a C1 apodization of $10^\circ$ for the latter.
$\langle\beta\rangle$ denotes the ensemble-averaged posterior mean,
and $\langle\sigma_\beta\rangle$ denotes the mean posterior
standard deviation. The quoted uncertainties correspond to the
standard errors of the respective ensemble means.
The residual bias $b_\beta = \langle\beta\rangle - \beta_{\rm true}$
is normalized by $\langle\sigma_\beta\rangle$.
}
\label{tab:param_recovery_ensemble_plus}
\end{table}

\begin{table}
\centering
\small
\setlength{\tabcolsep}{6pt}
\begin{tabular}{llcccc}
\hline
Method &
Parameter &
$\beta_{\rm true}$ &
$\langle\beta\rangle$ &
$\langle\sigma_\beta\rangle$ &
$b_\beta/\langle\sigma_\beta\rangle$ \\
\hline

OQE
& $r$
& 0.031
& $0.03149 \pm 0.00020$
& $0.00272 \pm 3.24\times10^{-6}$
& $+0.180$ \\

& $A_L$
& 0.985
& $0.98848 \pm 0.00103$
& $0.01474 \pm 1.84\times10^{-5}$
& $+0.236$ \\

\hline

pseudo-$C_\ell$ (C1 $10^\circ$)
& $r$
& 0.031
& $0.03070 \pm 0.00022$
& $0.00309 \pm 3.87\times10^{-6}$
& $-0.097$ \\

& $A_L$
& 0.985
& $0.98645 \pm 0.00114$
& $0.01666 \pm 1.75\times10^{-5}$
& $+0.087$ \\

\hline
\end{tabular}

\caption{
Same as Table~\ref{tab:param_recovery_ensemble_plus}, but for
input parameters $r_{\rm true}=0.031$ and
$A_{L,\rm true}=0.985$.
}
\label{tab:param_recovery_ensemble_minus}
\end{table}

As shown in Table~\ref{tab:oqe_iteration}, the iterative update substantially reduces the residual biases in both test cosmologies. For $A_{L,\rm true}=1.015$, the normalized biases decrease in magnitude from $0.146$ to $-0.009$ for $r$ and from $-0.306$ to $-0.099$ for $A_L$. Similarly, for $A_{L,\rm true}=0.985$, they decrease from $0.180$ to $0.080$ for $r$ and from $0.236$ to $0.024$ for $A_L$. In all cases, the mean posterior uncertainties remain nearly unchanged.

These results support the interpretation that the residual shifts observed in the initial OQE estimates are associated with the choice of fiducial cosmology. A single update brings the ensemble averaged recovered parameters closer to their input values for displacements both approximately along and transverse to the parameter degeneracy, demonstrating that an iterative approach can mitigate the fiducial dependence of the estimator without compromising its statistical precision.

\begin{table}
\centering
\small
\setlength{\tabcolsep}{8pt}
\begin{tabular}{llcccc}
\hline
$A_{L,\rm true}$ &
Parameter &
\multicolumn{2}{c}{Initial fiducial} &
\multicolumn{2}{c}{Updated fiducial} \\
\cline{3-4}\cline{5-6}
&
&
$\langle\beta\rangle$ &
$b_\beta/\langle\sigma_\beta\rangle$ &
$\langle\beta\rangle$ &
$b_\beta/\langle\sigma_\beta\rangle$ \\
\hline

1.015
& $r$
& 0.03140
& +0.146
& 0.03098
& -0.009 \\

& $A_L$
& 1.01048
& -0.306
& 1.01353
& -0.099 \\

\hline

0.985
& $r$
& 0.03149
& +0.180
& 0.03122
& +0.080 \\

& $A_L$
& 0.98848
& +0.236
& 0.98536
& +0.024 \\

\hline
\end{tabular}

\caption{
Effect of a single iterative update of the OQE fiducial cosmology
on parameter recovery for the SO-like configuration.
Results are shown for the two displaced cosmologies,
with $r_{\rm true}=0.031$ in both cases, using 200 independent
CMB and noise realizations.
The initial fiducial parameters are
$(r_{\rm fid},A_{L,\rm fid})=(0.034,1)$.
For each cosmology, the updated fiducial parameters are set
to the ensemble-averaged posterior means obtained from the
initial estimation.
The table reports the ensemble-averaged posterior means
and the corresponding normalized biases,
$b_\beta/\langle\sigma_\beta\rangle$.
The mean posterior uncertainties remain nearly unchanged
after the update.
}
\label{tab:oqe_iteration}
\end{table}

\section{Discussion}
\label{sec:discussion}

In this section we discuss the implications of the results presented above. We first examine how the advantage of the OQE over the pseudo-$C_\ell$ estimator depends on the survey geometry and the apodization scale. We then discuss the fiducial dependence of the OQE and its mitigation through a single iterative update. Finally, we address the limitations of the current approach and outline directions for future work.

The gain provided by the OQE depends on the characteristics of the observed region, including its geometry and noise distribution, as well as on the specific implementation of the pseudo-$C_\ell$ estimator. For the SO-like configuration, which includes a more complex survey boundary and a realistic inhomogeneous noise distribution, the inverse-covariance weighting of the OQE provides a more efficient extraction of the cosmological information than the pseudo-$C_\ell$ approach. The difference between the two estimators is smaller for the simpler QUBIC-like configuration. This behaviour is also reflected in the cosmological parameter constraints presented in Section~\ref{sec:constraint}. For the SO-like configuration, the Fisher analysis gives $\sigma_r=0.00285$ and $\sigma_{A_L}=0.0154$ for the OQE, compared with $\sigma_r=0.00328$ and $0.00323$, and $\sigma_{A_L}=0.0170$ and $0.0174$, for the pseudo-$C_\ell$ estimator with C1 apodizations of $5^\circ$ and $10^\circ$, respectively. These values correspond to reductions in the marginalized uncertainties on $r$ and $A_L$ of approximately $13\%$ and $9\%$ for the $5^\circ$ apodization, and $12\%$ and $11\%$ for the $10^\circ$ apodization. For the QUBIC-like configuration, the corresponding improvements are approximately $6\%$ and $8\%$ for the $5^\circ$ apodization, and $7\%$ and $11\%$ for the $10^\circ$ apodization. These results are obtained using the 16 bandpowers within the multipole range $24\leq\ell<927$, corresponding to effective multipoles $33\lesssim\ell_b\lesssim849$.

The relative improvement achieved by the OQE in the SO-like configuration is further supported by the full MCMC analysis over 200 independent realizations for each of the two displaced cosmologies. Adopting a C1 apodization of $10^\circ$ for the pseudo-$C_\ell$ estimator, the ensemble-averaged posterior standard deviations are consistent with the uncertainties predicted in Table~\ref{tab:err}. Furthermore, although increasing the apodization scale from $5^\circ$ to $10^\circ$ reduces the effective sky fraction by approximately $12\%$ and $10\%$ for the SO-like and QUBIC-like configurations, respectively, the marginalized parameter uncertainties obtained from the Fisher analysis differ by less than $4\%$ between the two apodization scales. Within the multipole range considered, the statistical sensitivity of the pseudo-$C_\ell$ estimator therefore exhibits only a weak dependence on the adopted C1 apodization scale, and the improvement achieved by the OQE remains robust to this choice.

Regarding the residual parameter biases, the OQE results demonstrate that the dependence on the assumed fiducial cosmology can be substantially mitigated through an iterative update. As shown in Table~\ref{tab:oqe_iteration}, the initial normalized parameter biases reach approximately $0.3$ times the corresponding posterior uncertainties. After a single update of the fiducial cosmology, all normalized biases are reduced to values below $0.1$, while the mean posterior uncertainties remain practically unchanged. In contrast, the pseudo-$C_\ell$ estimator does not require an assumed fiducial power spectrum for the estimation of the bandpowers. Nevertheless, small residual parameter shifts are also observed for this estimator, with normalized biases below $0.23$ for both parameters and both test cosmologies (see Tables~\ref{tab:param_recovery_ensemble_plus} and \ref{tab:param_recovery_ensemble_minus}). 

Unlike the pure pseudo-$C_\ell$ approach, the OQE does not require mask apodization for the suppression of $E$-to-$B$ leakage, thereby avoiding the associated trade-off between effective sky coverage and the suppression of boundary effects. The analysis presented in Appendix~\ref{appx3} demonstrates that the suppression of residual leakage depends not only on the apodization scale but also on the adopted apodization profile. In particular, the C1 apodizations provide substantially better suppression of residual leakage than the Smooth apodizations considered in this work. Although a more comprehensive optimization of the pseudo-$C_\ell$ estimator could involve exploring additional apodization scales, alternative window functions, and different weighting schemes, the results obtained here demonstrate that the advantage of the OQE persists for both C1 apodization scales investigated.

Expressed in terms of the effective marginalized Fisher information, $F_{\mathrm{eff},\beta}=1/\sigma_\beta^2$, the reductions in parameter uncertainties for the SO-like configuration correspond to information gains of approximately $32\%$ and $28\%$ for $r$, and $21\%$ and $27\%$ for $A_L$, relative to the pseudo-$C_\ell$ estimator with C1 apodizations of $5^\circ$ and $10^\circ$, respectively. For the QUBIC-like configuration, the corresponding information gains are approximately $14\%$ and $15\%$ for $r$, and $17\%$ and $26\%$ for $A_L$. The improvement in the joint parameter constraints can be quantified through $\sqrt{\det\mathbf F_{\mathrm{OQE}}/\det\mathbf F_{\mathrm{pseudo}\text{-}C_\ell}}$, which represents the ratio of the areas of the corresponding Gaussian confidence ellipses in the $(r,A_L)$ plane. For the SO-like configuration, we obtain values of approximately $1.25$ and $1.28$ for the $5^\circ$ and $10^\circ$ apodizations, respectively, implying that the OQE confidence regions are approximately $20\%$ and $22\%$ smaller in area than the corresponding pseudo-$C_\ell$ ones. For the QUBIC-like configuration, the corresponding ratios are $1.17$ and $1.22$, equivalent to reductions in the confidence region areas of approximately $15\%$ and $18\%$.

Under the approximate scaling $\mathbf F\propto f_{\rm sky}$, these ratios can be interpreted in terms of equivalent gains in sky coverage: the pseudo-$C_\ell$ estimator would require approximately $25$--$28\%$ more sky coverage for the SO-like configuration, and $17$--$22\%$ for the QUBIC-like configuration, to achieve the same joint constraining power as the OQE.

Both estimators deviate from the input spectrum in the lowest multipole bin ($4 \le \ell < 24$), which was therefore excluded from the parameter inference. For the pseudo-$C_\ell$ estimator, this deviation can be attributed to the additional mode coupling introduced by $B$-mode purification of the apodized mask (Appendix~\ref{appx3}). The window function of this bandpower extends well beyond its nominal range, whereas the remaining bins are well localized. A standard alternative would be to convolve the theoretical spectrum with the bandpower window functions, both when assessing the bias and in the likelihood. Here, however, we compare both estimators against the same top-hat binned input spectrum, so that any departure from it reflects the response of each estimator rather than being absorbed into the theoretical prediction. For the OQE, the origin of the deviation has not been established and requires further investigation. Several factors may contribute. First, the estimator measures the amplitude of the fiducial spectrum within each bin, which may differ from the top-hat average of the true spectrum when the spectral shape changes significantly across the bin, as is the case for the primordial contribution at these scales. Second, the small number of modes in this bin may affect the finite-difference estimate of the Fisher matrix. Third, the correspondence between spherical multipoles and planar Fourier modes may break down at scales comparable to the size of the projected patch. Since both estimators are affected only in this bin, we chose to exclude it rather than correct each estimator separately. Moreover, these scales are generally not accessible to ground-based experiments because of atmospheric noise and time-domain filtering, and SO $B$-mode forecasts restrict the analysis to $\ell \ge 30$~\cite{2024A&A...686A..16W}.

Nevertheless, the validity of the approach has only been demonstrated for sky regions comparable in size to those considered in this work. For substantially larger areas, such as those observed by the Simons Observatory Large Aperture Telescope (LAT), the distortions and mode mixing induced by the projection would become relevant and would require a different treatment. A natural extension would be to avoid the tangent-plane approximation and perform the analysis directly on the sphere. One concrete step in this direction is to adapt our pipeline to the \texttt{pixell}\footnote{\url{https://github.com/simonsobs/pixell}} library, widely used within the Simons Observatory analysis framework. \texttt{pixell} represents the sphere on a two-dimensional rectangular grid in the Plate Carrée (CAR) pixelization, so planar convolutional networks can still be used, and it provides spherical harmonic transforms on that grid. This would allow the OQE to be formulated directly in terms of spherical multipoles, removing the projection-induced mode mixing. It would also help isolate the origin of the deviation found in the lowest multipole bin, by separating projection effects from the fiducial-shape dependence of the estimator and the limited number of modes at the largest scales.

The pipeline also provides Wiener-filtered $E$- and $B$-mode maps as intermediate products, which may be valuable for applications beyond power spectrum estimation. In particular, the reconstructed $E_{\rm WF}$ map could be incorporated into a delensing pipeline, where an estimate of the $E$-mode polarization field is combined with a tracer or reconstruction of the lensing potential to predict and subtract the lensed $B$-mode contribution. Exploring the performance of the neural network WF reconstruction in this context constitutes a natural direction for future work.

\section{Conclusions}
\label{sec:conclusion}

We have extended our Wiener filtering and optimal quadratic estimation pipeline to realistic partial-sky CMB polarization observations on the sphere, representative of the sky coverage and inhomogeneous noise expected for ground-based experiments 
such as the Simons Observatory and QUBIC. The methodology builds upon our previous work~\citep{2025JCAP...05..058C}, where the WF reconstruction and subsequent OQE were developed for small patches under the flat-sky approximation. Since the neural network architecture operates on two-dimensional maps, extending to larger sky regions requires projecting the spherical data onto a tangent plane. We therefore investigated different azimuthal projections to minimize the geometric distortions introduced by this procedure.

Among the projections considered, the Equidistant projection provides the best preservation of the information relevant to our analysis, as assessed in two complementary ways. First, in Appendix~\ref{appx1}, we compared the WF solution computed in the projected plane and subsequently mapped back onto the sphere with the WF computed directly on the sphere. Second, in Appendix~\ref{appx2}, we quantified the mode mixing induced by the projection by studying the distribution of Fourier modes associated with individual spherical multipoles. The Equidistant projection produces the narrowest mode-mixing kernels. These tests support the use of planar convolutions and Fourier transforms for the sky regions and angular scales considered in this work, provided that the projection and multipole binning are appropriately chosen. We also derived the optimal quadratic estimator for the case where the data are projected onto the plane, showing that the multipole binning must be chosen broader than the mode-mixing kernel width to avoid correlations between neighboring bins.

We tested the full methodology using SO-like and QUBIC-like configurations, including realistic sky coverage and inhomogeneous noise. For both configurations, the OQE successfully recovers an input power spectrum that differs from the fiducial spectrum used to construct the estimator, as presented in Figure~\ref{fig:rel_diff}. Above the lowest multipole bin, the mean estimates obtained from 200 independent realizations fluctuate around the target spectrum without evidence of a significant systematic bias. We then compared these results with the standard pseudo-$C_\ell$ approach implemented in \texttt{NaMaster}. Both estimators deviate from the input spectrum in the lowest multipole bin ($4 \le \ell < 24$), which was excluded from the parameter inference. For the pseudo-$C_\ell$ estimator, this deviation can be attributed to the mode coupling introduced by $B$-mode purification, while its origin in the OQE requires further investigation. Over the remaining multipoles, both methods recover the underlying power spectrum, and Figure~\ref{fig:sigma} shows that the OQE provides smaller bandpower uncertainties, with the largest improvement occurring at low multipoles, where the primordial $B$-mode contribution is most relevant. For the SO-like configuration, this translates into a reduction of the marginalized uncertainties of approximately $12$--$13\%$ on $r$ and $9$--$11\%$ on $A_L$ relative to the pseudo-$C_\ell$ estimator with C1 apodizations of $5^\circ$ and $10^\circ$ (Table~\ref{tab:err}).

Finally, we tested the recovery of the tensor-to-scalar ratio $r$ and the
lensing amplitude $A_L$ when the underlying cosmology is displaced from the
fiducial model around which the OQE is constructed. Using MCMC posterior
sampling, we considered cosmologies in which $r$ is displaced by approximately
$-1\sigma$ and $A_L$ by $+1\sigma$ or $-1\sigma$, corresponding to displacements
approximately along the $r$--$A_L$ degeneracy direction and transverse to it,
respectively. For the particular CMB and noise realization considered, both the
OQE and pseudo-$C_\ell$ estimators recover the input parameters within the
$68\%$ credible regions, as shown in
Figure~\ref{fig:posterior_displacements}. The OQE posteriors are narrower,
consistent with the Fisher analysis and with the larger amount of information
retained by the optimal estimator.

In addition, we performed the cosmological inference on 200 independent
realizations (Tables~\ref{tab:param_recovery_ensemble_plus}
and~\ref{tab:param_recovery_ensemble_minus}) and found no appreciable systematic
offset in the recovered parameters: the residual biases remain well below the
statistical uncertainty for both estimators. Moreover, the small residuals of the OQE, associated with the choice of fiducial cosmology, are substantially reduced after a single
iteration of the fiducial model (Table~\ref{tab:oqe_iteration}).

Overall, our results demonstrate that the neural network Wiener filtering and optimal quadratic estimation framework can be extended from the flat-sky regime to realistic partial-sky CMB observations through an appropriate spherical-to-planar projection. By combining the computational efficiency of the neural network WF with the inverse-covariance weighting of the OQE, the proposed pipeline provides an efficient approach for extracting the information contained in CMB polarization maps, particularly on the large angular scales relevant for constraining primordial $B$-modes. These results establish a solid foundation for applying the proposed pipeline to real CMB data from experiments such as the Simons Observatory and QUBIC.

\appendix
\section{Wiener filtering on the sphere and the projected plane}
\label{appx1}

In section~\ref{sec:WF}, we showed that the WF solution obtained in the projected plane is equivalent to the spherical WF solution projected onto the plane, provided the relations in Eqs.~\eqref{eq:relations} hold, i.e. $\hat{\mathbf{s}}_{\rm sph} = \mathbf{P}^{\dagger}\hat{\mathbf{s}}_{\rm pln}$.

The operator $\mathbf{P}$ includes the mapping from spherical coordinates onto planar coordinates, $(\theta,\phi)\rightarrow(\rm x, \rm y)$, and the subsequent interpolation onto a rectangular grid of $ \rm N_x^{\rm pixels}\times \rm N_y^{\rm pixels}$. To assess the validity of performing the WF after projecting a spherical CMB map onto the plane, we consider the simplest case of full-sky temperature maps with homogeneous noise, for which the WF solution can be obtained analytically. We then select a sky region and project it onto a rectangular planar grid fully contained within the selected patch, such that no additional binary mask is required in the plane. The resulting projected region covers approximately $55.81 {\rm deg}^2$. The WF is computed on this projected map, and the resulting solution is mapped back onto the sphere and compared with the corresponding region of the full-sky Wiener-filtered solution. 

The WF kernels in harmonic and Fourier space are given by
\begin{equation}
\begin{aligned}
W_\ell &= \frac{B_\ell C_\ell}{C_\ell B_\ell^{2} + N_\ell} \\
W_k &= \frac{B_k C_k}{C_k B_k^{2} + N_k},
\end{aligned}
\label{eq:wfsol}
\end{equation}
where $W_\ell$ is the WF kernel on the sphere, while $W_k$ is its flat-sky counterpart. Rather than performing the corresponding convolutions in configuration space, we apply the filters directly in harmonic and Fourier space,
\begin{equation}
\begin{aligned}
\hat{\rm s}_{\ell m} &= W_\ell  {\rm d}_{\ell m} \\
\hat{\rm s}_{\mathbf{k}} &= W_k {\rm d}_{\mathbf{k}},
\end{aligned}
\end{equation}
and subsequently transform the filtered maps back to configuration space.

\begin{figure}
\centering
\includegraphics[width=1\columnwidth]{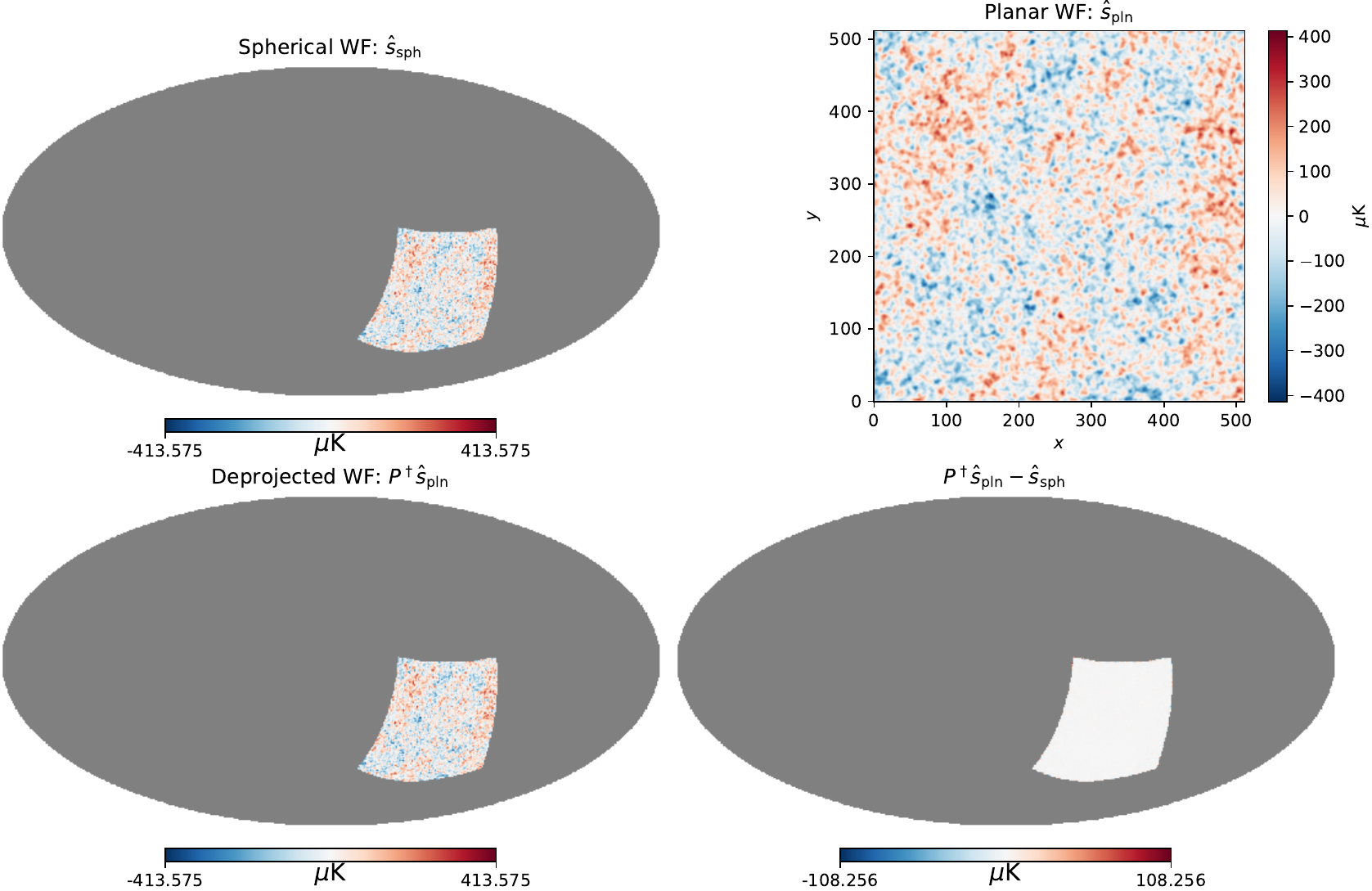}
\caption{
Comparison between the WF solutions computed directly 
on the sphere and in the projected plane. 
Upper left: spherical WF $\hat{\mathbf{s}}_{\rm sph}$, restricted to the selected sky region. 
Upper right: planar WF $\hat{\mathbf{s}}_{\rm pln}$, 
obtained after projecting the data onto the plane. Lower left: planar WF mapped back onto the sphere, 
$\mathbf{P}^\dagger\hat{\mathbf{s}}_{\rm pln}$. 
Lower right: residual $\mathbf{P}^\dagger\hat{\mathbf{s}}_{\rm pln} - 
\hat{\mathbf{s}}_{\rm sph}$, which is small compared to the 
amplitude of the WF maps.}
\label{fig:mollview_plots}
\end{figure}

Figure~\ref{fig:mollview_plots} illustrates the comparison scheme. The upper left panel shows the spherical WF, $\hat{\mathbf{s}}_{\rm sph}$, restricted to the selected sky region, while the upper right panel shows the planar WF, $\hat{\mathbf{s}}_{\rm pln}$, obtained after projecting the data onto the plane. The lower left panel shows the planar WF mapped back onto the sphere, $\mathbf{P}^{\dagger}\hat{\mathbf{s}}_{\rm pln}$, which is directly compared with the spherical WF. The resulting residual, $\mathbf{P}^{\dagger}\hat{\mathbf{s}}_{\rm pln}-\hat{\mathbf{s}}_{\rm sph}$, is shown in the lower right panel. Qualitatively, the residual is small compared with the amplitude of the Wiener-filtered maps. Larger discrepancies can be expected near the boundaries of the projected region, since the spherical WF is computed using the full-sky map and therefore incorporates information from neighboring pixels outside the selected patch. This information is not available when the WF is computed directly on the projected region. In addition, the Fourier space implementation of the planar WF implicitly assumes periodic boundary conditions, effectively treating opposite edges of the rectangular grid as adjacent. These two effects therefore contribute to the observed boundary discrepancies.

\begin{figure}
\centering
\includegraphics[width=1\columnwidth]{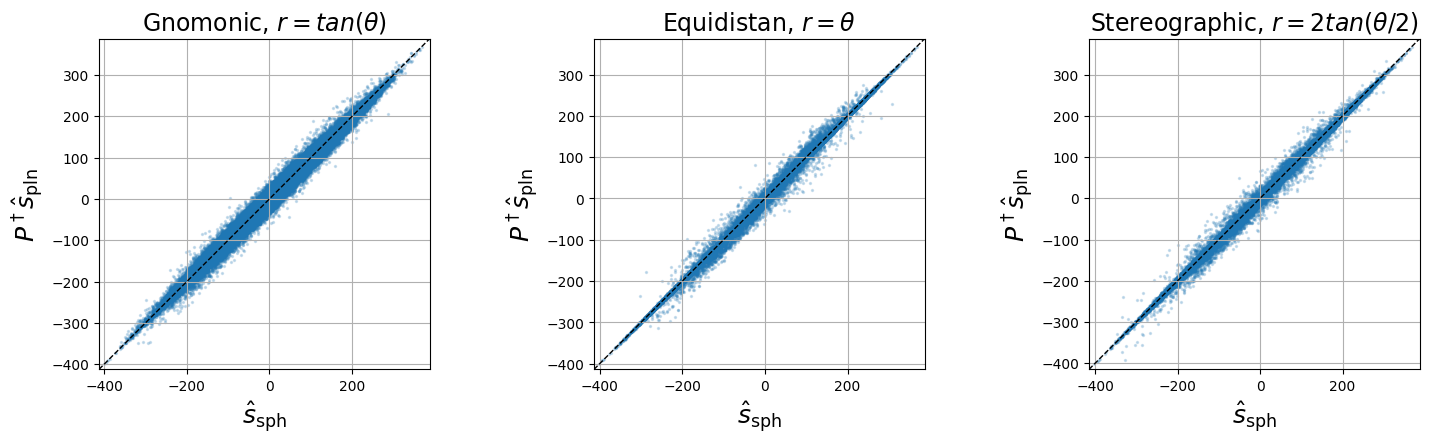}
\caption{Pixel-by-pixel comparison between the spherical WF solution $\hat{\mathbf{s}}_{\rm sph}$ and the planar WF solution 
mapped back onto the sphere $\mathbf{P}^{\dagger}\hat{\mathbf{s}}_{\rm pln}$, 
for the different projections considered. The dashed line indicates the ideal one-to-one relation.
}
\label{fig:scatter_plots}
\end{figure}

We assess which of the different projections introduced in section~\ref{sec:proj} preserve approximately the equivalence between the planar and spherical WF solutions. Figure~\ref{fig:scatter_plots} compares the Wiener-filtered solution obtained directly on the sphere with the planar solution mapped back onto the sphere for the different projections considered (Gnomonic, Equidistant and Stereographic). The Gnomonic projection exhibits greater scatter than the Equidistant and Stereographic projections.

\begin{figure}
\centering
\includegraphics[width=1\columnwidth]{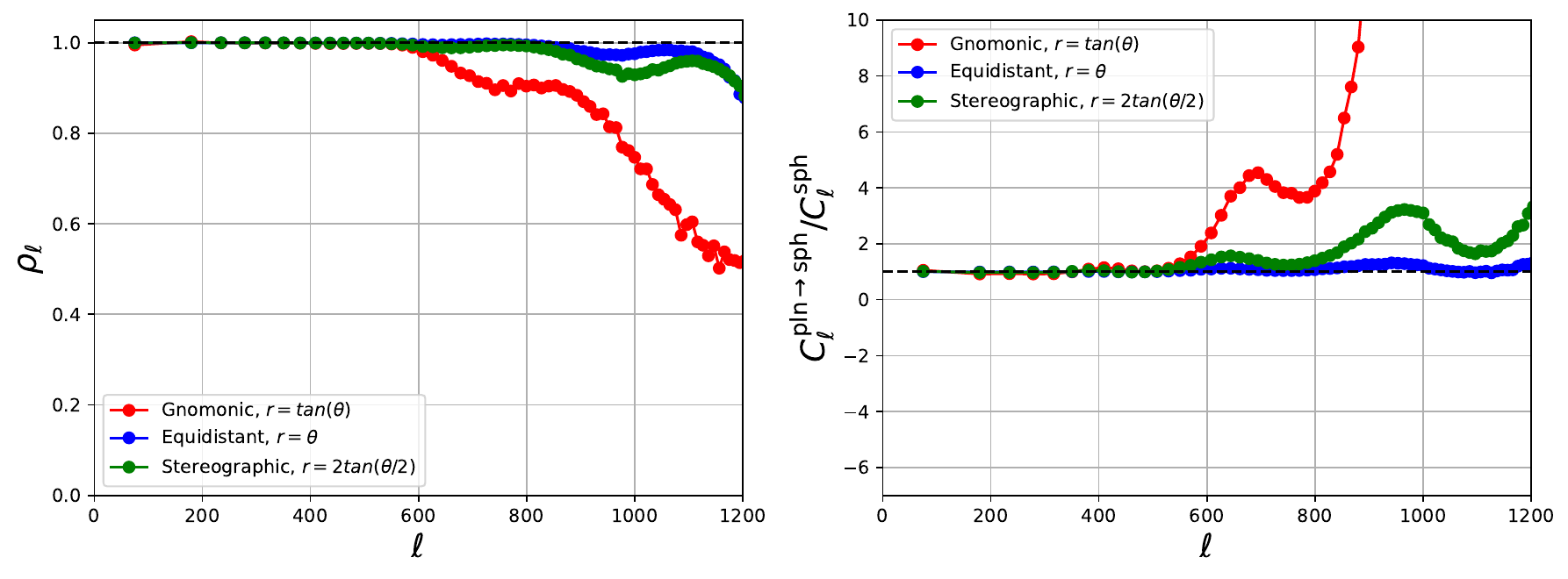}
\caption{Cross-correlation coefficient $\rho_\ell$ between the spherical WF solution $\hat{\mathbf{s}}_{\rm sph}$ and the 
planar WF mapped back onto the sphere $\mathbf{P}^\dagger\hat{\mathbf{s}}_{\rm pln}$, for the different projections considered. A value 
of $\rho_\ell = 1$ indicates perfect agreement between the 
two solutions at a given angular scale.
}
\label{fig:cross_correlation}
\end{figure}

In addition, we compute the cross-correlation coefficient between the WF solution obtained directly on the sphere and the planar WF mapped back onto the sphere,
\begin{equation}
\rho_\ell =
\frac{
C_\ell^{\rm sph \times pln}
}{
\sqrt{
C_\ell^{\rm sph \times sph}
C_\ell^{\rm pln \times pln}
}
},
\end{equation}
where $C_\ell^{\rm sph \times pln}$ denotes the cross-power spectrum between $\hat{\mathbf{s}}_{\rm sph}$ and $\mathbf{P}^{\dagger}\hat{\mathbf{s}}_{\rm pln}$, while $C_\ell^{\rm sph \times sph}$ and $C_\ell^{\rm pln \times pln}$ are their respective auto-power spectra. The spectra are computed over the selected sky region using the pseudo-$C_\ell$ method. The resulting cross-correlation coefficients for the different projections are shown in Figure~\ref{fig:cross_correlation}.

The Equidistant projection yields a cross-correlation coefficient (blue curve) close to unity across all scales, outperforming the other projections. Specifically, the Gnomonic projection exhibits the worst values of the cross-correlation (red curve), as it deviates from one for scales beyond $\ell \sim 600$. 

The presence of distortions is unavoidable when the projected region extends beyond the regime where the flat-sky approximation is most accurate. Nevertheless, these results suggest that for the area considered here, the Equidistant projection is better suited to minimize the discrepancies between the spherical and projected-plane solutions. Therefore, by adopting an appropriate projection, the WF can be computed in the projected plane and subsequently mapped back onto the sphere while retaining most of the information contained in the spherical solution. The Equidistant projection is therefore adopted throughout this work.

\section{Effects of sky projection on Fourier modes}
\label{appx2}

A field defined on the sphere can be expanded in the basis of spherical harmonics $Y_{\ell m}$. In the flat-sky limit, where the curvature of the sphere can be neglected and the geometry is approximately Euclidean, the corresponding natural basis is given by plane waves. In this regime, spherical multipoles can be associated with two-dimensional Fourier modes, with
\begin{equation}
\ell(\ell + 1) \longleftrightarrow |\mathbf{k}|^2,
\end{equation}

Throughout this work, we project a finite patch of the sky onto a plane in order to perform convolutional operations using Fourier methods. Although the angular extent of the regions considered is not restricted to the regime in which the flat-sky approximation is exact, different projections introduce different degrees of distortions. As the size of the projected region increases, the distortions introduced by the mapping become more relevant and the simple one-to-one correspondence between spherical and Fourier modes becomes approximate. Consequently, a given spherical harmonic mode is no longer mapped into a single Fourier mode, but can instead contribute to a range of Fourier modes, introducing additional mode mixing associated with the projection. 

\begin{figure}
\centering
\includegraphics[width=1\columnwidth]{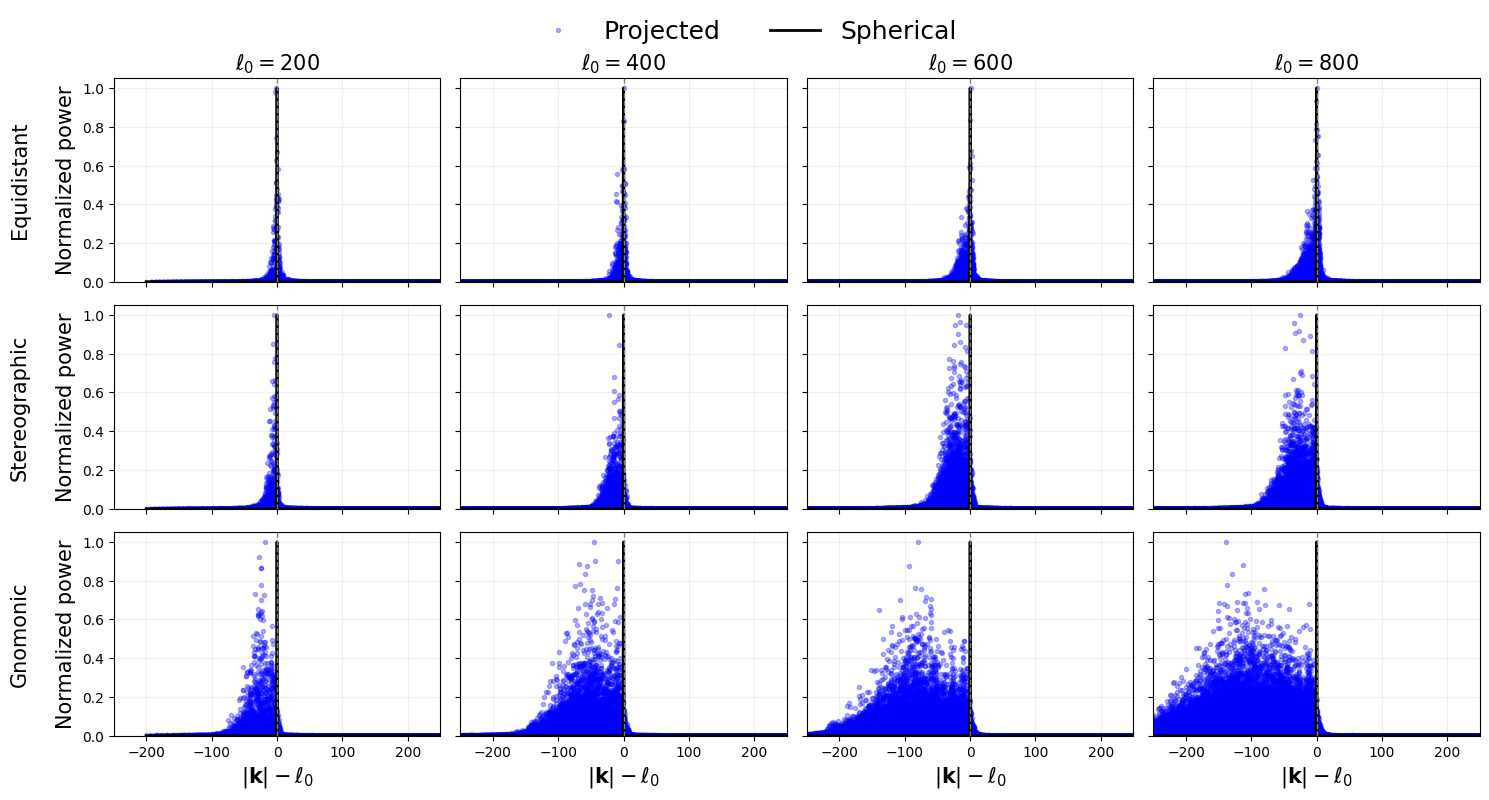}
\caption{Mode mixing induced by the different sky projections for input spherical modes $\ell_0=200$, $400$, $600$, and $800$ (columns). Each row corresponds to a different projection. The horizontal axis shows the Fourier modes relative to the input spherical multipole, $\Delta\ell=|\mathbf{k}|-\ell_0$, while the power spectra are normalized to their maximum to facilitate the comparison of their widths. The vertical dashed line at $\Delta\ell=0$ marks the input spherical mode.}
\label{fig:mixing}
\end{figure}

We assess the mode mixing introduced by each projection by considering spherical maps whose power is in one single multipole $\ell_0$. Each map is projected onto the plane using the different projections considered in this work, and its Fourier transform is subsequently computed. We then examine the distribution of Fourier modes $|\mathbf{k}|$ associated with each input spherical multipole $\ell_0$, as shown in Figure~\ref{fig:mixing}.

Each row of Figure~\ref{fig:mixing} corresponds to a different projection, while the columns show the four input spherical modes, $\ell_0=200$, $400$, $600$, and $800$. The blue curves represent the distribution of Fourier modes associated with each input multipole. For all projections, the width of the Fourier mode distribution increases with increasing $\ell_0$, indicating that the mode mixing becomes more significant toward smaller angular scales. In addition to this broadening, the distributions exhibit a shift toward smaller Fourier modes with respect to the corresponding input spherical multipole.

The width of the Fourier mode distribution, quantified in Table~\ref{tab:width}, is calculated as the $[84\rm th - 16 \rm th]$ percentiles. The Equidistant projection consistently produces the narrowest distributions, with the width increasing from $7.45$ at $\ell_0=200$ to $23.81$ at $\ell_0=800$. The Stereographic projection exhibits a larger broadening, from $10.69$ to $44.74$ over the same range, while the Gnomonic projection introduces substantially stronger mode mixing, with widths increasing from $36.09$ to $134.31$. These results are consistent with the cross-correlation analysis, presented in Appendix~\ref{appx1}, for which the Equidistant projection provides the closest agreement between the spherical and projected-plane WF solutions.

Therefore, when defining the multipole binning scheme used for the power spectrum computation described in section~\ref{sec:power}, and in particular for the application of Eq.~\eqref{eq:El}, the bin width $\Delta\ell$ should be chosen larger than the width reported in Table~\ref{tab:width} to avoid correlations between neighboring bins.

\begin{table}
\centering
\begin{tabular}{c c c c}
\hline
$\ell_0$ & Equidistant & Stereographic & Gnomonic \\
\hline
200 & 7.45  & 10.69 & 36.09  \\
400 & 11.04 & 22.27 & 72.90  \\
600 & 17.39 & 31.62 & 100.34 \\
800 & 23.81 & 44.74 & 134.31 \\
\hline
\end{tabular}
\caption{Width of the Fourier mode distribution obtained after projecting maps whose input power is confined to a single spherical multipole $\ell_0$. Smaller values indicate a lower degree of mode mixing.}
\label{tab:width}
\end{table}

\section{Pseudo-$C_\ell$ mask apodization}
\label{appx3}

In this work, we compare the proposed methodology based on the optimal quadratic estimator (OQE) for the estimation of the power spectrum with the widely used pseudo-$C_\ell$ estimator. The improvement achieved by the OQE over the pseudo-$C_\ell$ estimator depends on the specific implementation of the latter, particularly on the choice of mask apodization profile and angular scale adopted for $B$-mode purification. This choice involves a trade-off between the suppression of $E$-to-$B$ leakage and the loss of effective sky coverage, both of which affect the uncertainties of the recovered $BB$ power spectrum.

The pure pseudo-$C_\ell$ estimator attempts to eliminate the $E$-to-$B$ leakage provided that both the window function and its first derivative vanish at the boundary of the observed region~\cite{2009PhRvD..79l3515G}. To assess the performance of the different apodization schemes considered in this work, we generate 100 realizations of CMB polarization containing only $E$-modes ($C_\ell^{BB}=0$), without instrumental noise. The simulations are generated at $N_{\rm side}=512$ and convolved with a Gaussian beam with a FWHM of $23'$, following the observational setup of the SO-like configuration described in Section~\ref{sec:experimental}. We estimate the resulting $BB$ power spectra using the pure pseudo-$C_\ell$ estimator, considering Smooth apodizations with angular scales of $0.8^\circ$, $1.8^\circ$, and $3^\circ$, and C1 apodizations with angular scales of $5^\circ$ and $10^\circ$.

\begin{figure}
\centering
\includegraphics[width=0.7\columnwidth]{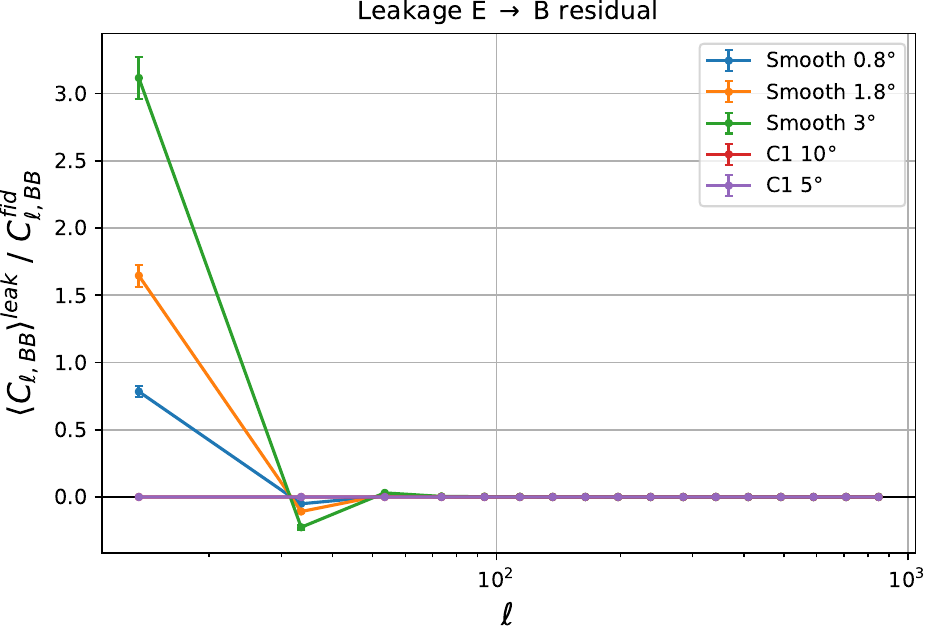}
\caption{Residual $E$-to-$B$ leakage of the pure pseudo-$C_\ell$ estimator for different mask apodization profiles and angular scales. The curves show the mean $BB$ power recovered from 100 noiseless realizations containing only $E$-modes ($C_\ell^{BB}=0$ in the input), divided by the fiducial $BB$ power spectrum of Table~\ref{tab:cosmo_params}. The fiducial spectrum is used only as a reference scale, so the ratio expresses the residual leakage as a fraction of the expected cosmological $B$-mode signal.}
\label{fig:leakage}
\end{figure}

Figure~\ref{fig:leakage} shows the mean residual $BB$ power recovered from these $E$-mode-only simulations, $\langle C_{\ell,{BB}} \rangle^{\rm leak}$, averaged over the 100 realizations. Since the input $B$-mode power is zero by construction, any non-zero $C_{\ell,BB}^{\rm leak}$ arises entirely from residual $E$-to-$B$ leakage. To assess its relevance, we express it relative to the expected cosmological signal, normalizing by the fiducial $BB$ power spectrum of Table~\ref{tab:cosmo_params} (including both the primordial contribution with $r_{\rm fid}=0.034$ and the lensing contribution). Note that this spectrum serves only as a reference scale: it is not the input of the simulations. The ratio $\langle C_{\ell,{BB}} \rangle^{\rm leak} / C_{\ell,BB}^{\rm fid}$ thus gives the residual leakage as a fraction of the $B$-mode signal that the analysis aims to measure.

The Smooth apodizations exhibit larger residual leakage than the C1 apodizations. Contrary to what one might expect, the residual leakage increases with the angular scale of the Smooth apodization. In contrast, the residual leakage for both C1 apodizations is consistent with zero within the statistical uncertainties, with the $10^\circ$ apodization exhibiting slightly lower values than the $5^\circ$ one. This behavior indicates that the residual $E$-to-$B$ leakage depends on the apodization profile and not only on its scale. Since the C1 profile provides the best suppression of residual leakage, it is the one adopted for the comparison with the OQE in Section~\ref{sec:results}.

Although $B$-mode purification suppresses $E$-to-$B$ leakage, it also modifies the mode-coupling properties of the estimator. To investigate this effect, we compute the mode-coupling matrices for the same observational configuration considered above, adopting a C1 apodization of $10^\circ$, with and without $B$-mode purification. 

The expectation value of the $BB$ pseudo-power spectrum is related to the underlying power spectra through

\begin{equation}
\left\langle \widetilde{C}_\ell^{BB} \right\rangle =
\sum_{\ell'} \left(
M_{\ell\ell'}^{BB,BB} C_{\ell'}^{BB}
+
M_{\ell\ell'}^{BB,EE} C_{\ell'}^{EE}
\right),
\end{equation}

where we neglect contributions from the $EB$ cross-spectrum. The block $M_{\ell\ell'}^{BB,BB}$ describes the coupling between different multipoles of the $BB$ power spectrum, while $M_{\ell\ell'}^{BB,EE}$ describes the coupling between the underlying $EE$ power spectrum and the $BB$ pseudo-spectrum. Note that, although the simulations considered above contain no $B$-modes, the $M_{\ell\ell'}^{BB,BB}$ block is generally non-zero, since the mode-coupling matrix characterizes the response of the estimator independently of the input power spectra.

\begin{figure}
\centering
\includegraphics[width=0.7\columnwidth]{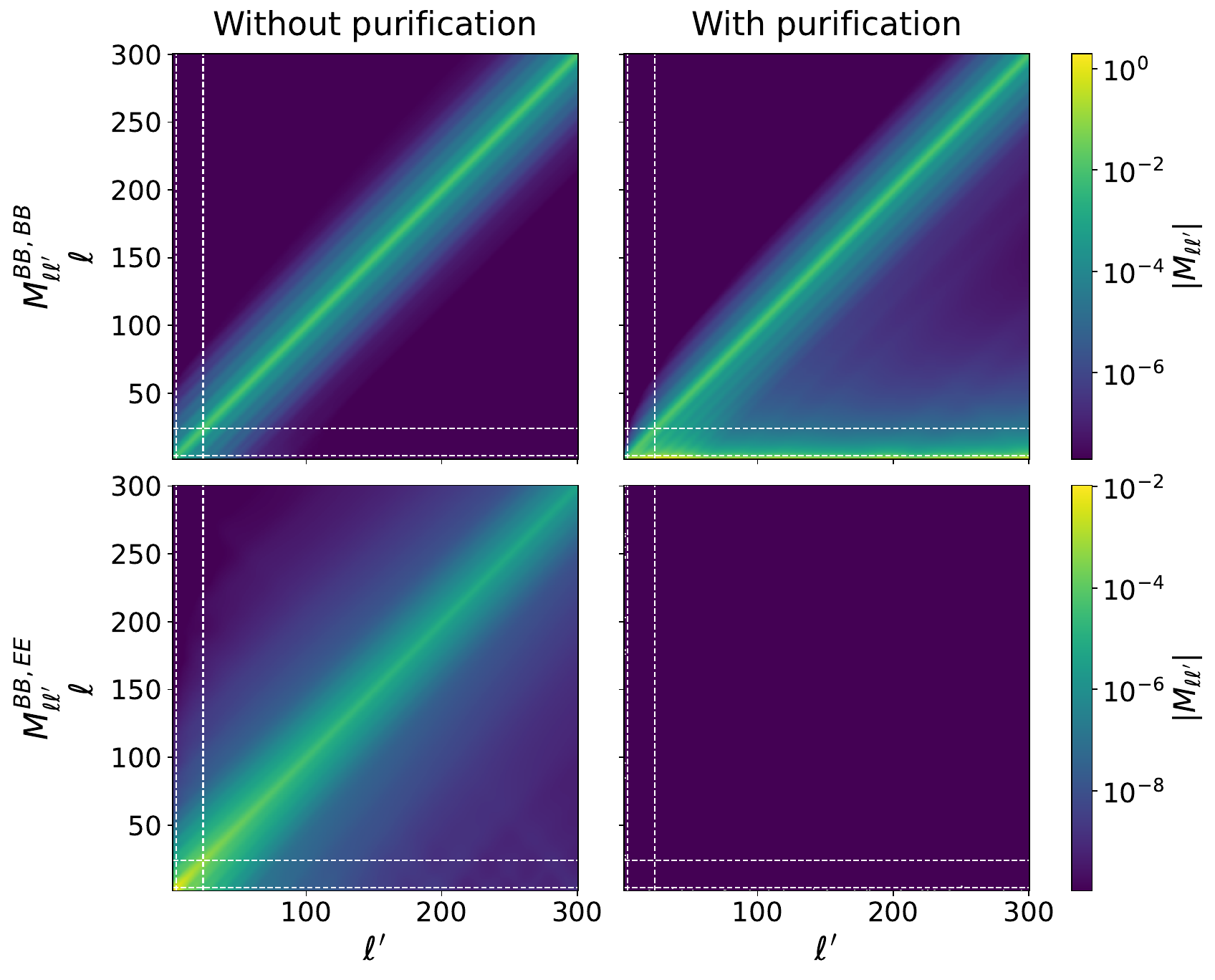}
\caption{Blocks of the mode-coupling matrix, $M^{BB,BB}$ (top) and $M^{BB,EE}$ (bottom), without (left) and with (right) $B$-mode purification, for a C1 apodization of $10^\circ$. The horizontal axis $\ell'$ corresponds to the multipoles of the underlying power spectrum, while the vertical axis $\ell$ corresponds to those of the pseudo-spectrum. The dashed lines indicate the boundaries of the lowest multipole bin ($4\leq\ell<24$).}
\label{fig:coupling_matrix}
\end{figure}

Figure~\ref{fig:coupling_matrix} shows the $M^{BB,BB}$ (top) and $M^{BB,EE}$ (bottom) blocks of the mode-coupling matrix, without (left) and with (right) $B$-mode purification. As expected, the $M^{BB,EE}$ block shows a substantial suppression of the $E$-to-$B$ coupling when purification is applied. However, the $M^{BB,BB}$ block exhibits enhanced mode coupling at low input multipoles $\ell'$, with their contribution extending over a broad range of multipoles $\ell$ of the pure pseudo-spectrum. As discussed in~\cite{2009PhRvD..79l3515G} (see their Figure~9), this additional mode coupling arises from the counterterms entering the definition of pure modes, which involve derivatives of the mask window function. Consequently, although purification suppresses the coupling between $E$- and $B$-modes, the additional coupling between different multipoles of the $BB$ spectrum may compromise the spectral localization of the recovered bandpowers at low multipoles.

%Although $B$-mode purification suppresses $E$-to-$B$ leakage, it also modifies the mode-coupling properties of the estimator. Figure~\ref{fig:coupling_matrix} shows the $BB\leftarrow BB$ and $BB\leftarrow EE$ blocks of the mode-coupling matrix, with (right panels) and without (left panels) $B$-mode purification. As expected, the $BB\leftarrow EE$ block in the bottom right panel shows a substantial suppression of the $E$-to-$B$ coupling when purification is applied. However, the $BB\leftarrow BB$ block in the upper right panel exhibits enhanced mode coupling at low input multipoles $\ell'$, with their contribution extending over a broad range of multipoles $\ell$ of the pure pseudo-spectrum. As discussed in~\cite{2009PhRvD..79l3515G} (see their Figure~9), this additional mode coupling arises from the counterterms entering the definition of pure modes, which involve derivatives of the mask window function. Consequently, although purification reduces the contribution from $E$-modes, it can compromise the spectral localization of the recovered $BB$ bandpowers at low multipoles. 

To investigate how the additional mode coupling introduced by $B$-mode purification affects the spectral localization of the recovered bandpowers, we examine the corresponding bandpower window functions. These functions describe the response of the estimated bandpowers to the underlying power spectrum after the decoupling procedure. 

\begin{figure}
\centering
\includegraphics[width=\columnwidth]{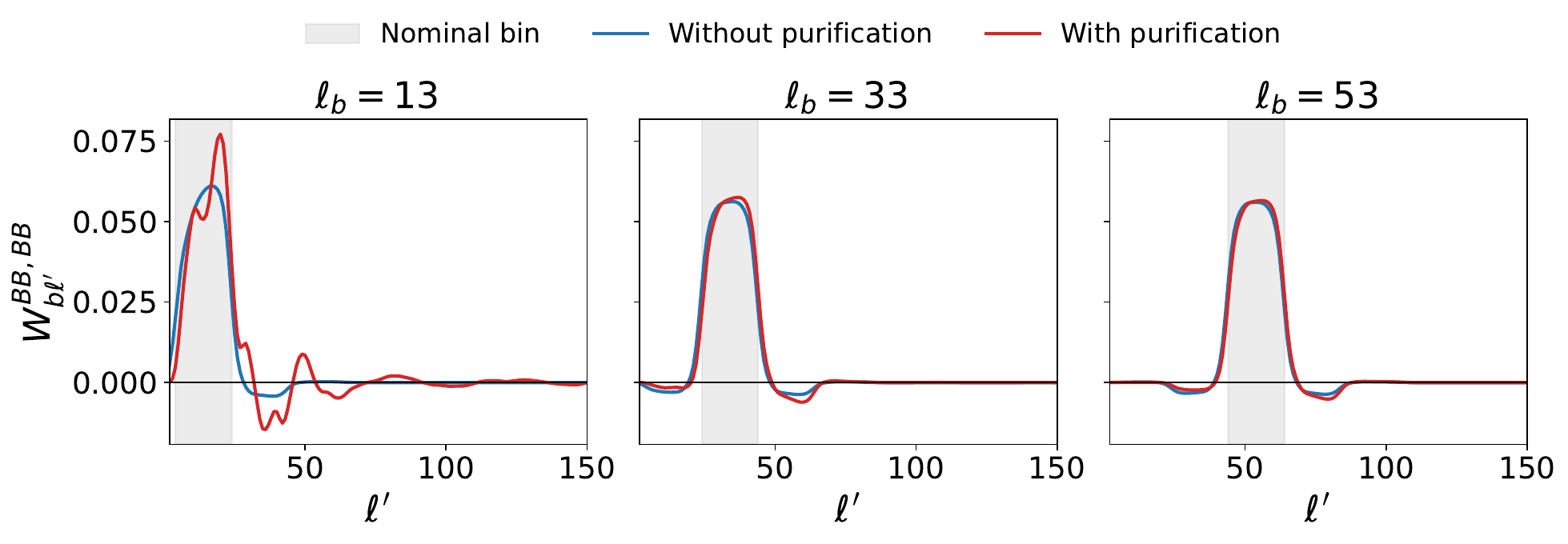}
\caption{$BB\leftarrow BB$ bandpower window functions for the first three multipole bins, without (blue) and with (red) $B$-mode purification. The grey shaded regions indicate the nominal multipole range of each bin, and $\ell_b$ denotes its effective multipole.}
\label{fig:bandpower_windows}
\end{figure}

Figure~\ref{fig:bandpower_windows} shows the bandpower window functions for the first three multipole bins, with and without $B$-mode purification, adopting the same apodized mask as in Figure~\ref{fig:coupling_matrix}. The grey shaded regions indicate the nominal multipole range of each bin. In the absence of purification, the window function of the lowest multipole bin is more localized around its nominal multipole range. When purification is applied, however, the corresponding window function exhibits extended oscillatory features, with both positive and negative contributions well beyond the nominal bin boundaries. This behaviour indicates that the lowest recovered bandpower is sensitive to power over a broad range of multipoles, rather than providing a localized measurement of the $BB$ power spectrum within its nominal multipole range. 

\acknowledgments

Part of the codes that gave the results presented here were done using Claude code. M.B.C. acknowledges a doctoral fellowship by CONICET and acknowledge useful conversations about \texttt{cobaya} to María Pía Piccirilli, Lucila Kraiselburd and Francisco Plaza.  C.G.S. acknowledges support from the Fondecyt Regular project 1262158 (ANID). M.Z. is supported by NSF 2209991 and NSF-BSF 2207583. The training of the
neural networks and the simulations used here were performed at the SNS Supercomputing Center, at the Institute for Advanced Studies, in Princeton.

%\paragraph{Note added.} This is also a good position for notes added
%after the paper has been written.

 \bibliographystyle{JHEP}
 \bibliography{bibliography.bib}

\providecommand{\href}[2]{#2}\begingroup\raggedright\begin{thebibliography}{10}

\bibitem{2020A&A...641A...6P}
{Planck Collaboration}, N.~{Aghanim}, Y.~{Akrami}, M.~{Ashdown}, J.~{Aumont}, C.~{Baccigalupi} et~al., \emph{{Planck 2018 results. VI. Cosmological parameters}}, \href{https://doi.org/10.1051/0004-6361/201833910}{\emph{\aap} {\bfseries 641} (2020) A6} [\href{https://arxiv.org/abs/1807.06209}{{\ttfamily 1807.06209}}].

\bibitem{1981PhRvD..23..347G}
A.H.~{Guth}, \emph{{Inflationary universe: A possible solution to the horizon and flatness problems}}, \href{https://doi.org/10.1103/PhysRevD.23.347}{\emph{Physical Review D} {\bfseries 23} (1981) 347}.

\bibitem{1982PhLB..108..389L}
A.D.~{Linde}, \emph{{A new inflationary universe scenario: A possible solution of the horizon, flatness, homogeneity, isotropy and primordial monopole problems}}, \href{https://doi.org/10.1016/0370-2693(82)91219-9}{\emph{Physics Letters B} {\bfseries 108} (1982) 389}.

\bibitem{1997PhRvD..55.1830Z}
M.~{Zaldarriaga} and U.~{Seljak}, \emph{{All-sky analysis of polarization in the microwave background}}, \href{https://doi.org/10.1103/PhysRevD.55.1830}{\emph{Physical Review D} {\bfseries 55} (1997) 1830} [\href{https://arxiv.org/abs/astro-ph/9609170}{{\ttfamily astro-ph/9609170}}].

\bibitem{1997PhRvD..55.7368K}
M.~{Kamionkowski}, A.~{Kosowsky} and A.~{Stebbins}, \emph{{Statistics of cosmic microwave background polarization}}, \href{https://doi.org/10.1103/PhysRevD.55.7368}{\emph{Physical Review D} {\bfseries 55} (1997) 7368} [\href{https://arxiv.org/abs/astro-ph/9611125}{{\ttfamily astro-ph/9611125}}].

\bibitem{2021PhRvL.127o1301A}
P.A.R.~{Ade}, Z.~{Ahmed}, M.~{Amiri}, D.~{Barkats}, R.B.~{Thakur}, C.A.~{Bischoff} et~al., \emph{{Improved Constraints on Primordial Gravitational Waves using Planck, WMAP, and BICEP/Keck Observations through the 2018 Observing Season}}, \href{https://doi.org/10.1103/PhysRevLett.127.151301}{\emph{Physical Review Letters} {\bfseries 127} (2021) 151301} [\href{https://arxiv.org/abs/2110.00483}{{\ttfamily 2110.00483}}].

\bibitem{2013ApJS..208...20B}
C.L.~{Bennett}, D.~{Larson}, J.L.~{Weiland}, N.~{Jarosik}, G.~{Hinshaw}, N.~{Odegard} et~al., \emph{{Nine-year Wilkinson Microwave Anisotropy Probe (WMAP) Observations: Final Maps and Results}}, \href{https://doi.org/10.1088/0067-0049/208/2/20}{\emph{The Astrophysical Journals} {\bfseries 208} (2013) 20} [\href{https://arxiv.org/abs/1212.5225}{{\ttfamily 1212.5225}}].

\bibitem{2020A&A...641A...5P}
{Planck Collaboration}, N.~{Aghanim}, Y.~{Akrami}, M.~{Ashdown}, J.~{Aumont}, C.~{Baccigalupi} et~al., \emph{{Planck 2018 results. V. CMB power spectra and likelihoods}}, \href{https://doi.org/10.1051/0004-6361/201936386}{\emph{\aap} {\bfseries 641} (2020) A5} [\href{https://arxiv.org/abs/1907.12875}{{\ttfamily 1907.12875}}].

\bibitem{2020JCAP...12..047A}
S.~{Aiola}, E.~{Calabrese}, L.~{Maurin}, S.~{Naess}, B.L.~{Schmitt}, M.H.~{Abitbol} et~al., \emph{{The Atacama Cosmology Telescope: DR4 maps and cosmological parameters}}, \href{https://doi.org/10.1088/1475-7516/2020/12/047}{\emph{Journal of Cosmology and Astroparticle Physics} {\bfseries 2020} (2020) 047} [\href{https://arxiv.org/abs/2007.07288}{{\ttfamily 2007.07288}}].

\bibitem{2020JCAP...12..045C}
S.K.~{Choi}, M.~{Hasselfield}, S.-P.P.~{Ho}, B.~{Koopman}, M.~{Lungu}, M.H.~{Abitbol} et~al., \emph{{The Atacama Cosmology Telescope: a measurement of the Cosmic Microwave Background power spectra at 98 and 150 GHz}}, \href{https://doi.org/10.1088/1475-7516/2020/12/045}{\emph{Journal of Cosmology and Astroparticle Physics} {\bfseries 2020} (2020) 045} [\href{https://arxiv.org/abs/2007.07289}{{\ttfamily 2007.07289}}].

\bibitem{2018ApJ...852...97H}
J.W.~{Henning}, J.T.~{Sayre}, C.L.~{Reichardt}, P.A.R.~{Ade}, A.J.~{Anderson}, J.E.~{Austermann} et~al., \emph{{Measurements of the Temperature and E-mode Polarization of the CMB from 500 Square Degrees of SPTpol Data}}, \href{https://doi.org/10.3847/1538-4357/aa9ff4}{\emph{The Astrophysical Journal} {\bfseries 852} (2018) 97} [\href{https://arxiv.org/abs/1707.09353}{{\ttfamily 1707.09353}}].

\bibitem{2020SPIE11443E..2FH}
M.~{Hazumi}, P.A.R.~{Ade}, A.~{Adler}, E.~{Allys}, K.~{Arnold}, D.~{Auguste} et~al., \emph{{LiteBIRD satellite: JAXA's new strategic L-class mission for all-sky surveys of cosmic microwave background polarization}},  in \emph{Space Telescopes and Instrumentation 2020: Optical, Infrared, and Millimeter Wave}, M.~{Lystrup} and M.D.~{Perrin}, eds., vol.~11443 of \emph{Society of Photo-Optical Instrumentation Engineers (SPIE) Conference Series}, p.~114432F, Dec., 2020, \href{https://doi.org/10.1117/12.2563050}{DOI} [\href{https://arxiv.org/abs/2101.12449}{{\ttfamily 2101.12449}}].

\bibitem{2019JCAP...02..056A}
P.~{Ade}, J.~{Aguirre}, Z.~{Ahmed}, S.~{Aiola}, A.~{Ali}, D.~{Alonso} et~al., \emph{{The Simons Observatory: science goals and forecasts}}, \href{https://doi.org/10.1088/1475-7516/2019/02/056}{\emph{Journal of Cosmology and Astroparticle Physics} {\bfseries 2019} (2019) 056} [\href{https://arxiv.org/abs/1808.07445}{{\ttfamily 1808.07445}}].

\bibitem{Hamilton2022}
J.C.~{Hamilton}, L.~{Mousset}, E.S.~{Battistelli}, P.~{de Bernardis}, M.A.~{Bigot-Sazy}, P.~{Chanial} et~al., \emph{{QUBIC I: Overview and science program}}, \href{https://doi.org/10.1088/1475-7516/2022/04/034}{\emph{Journal of Cosmology and Astroparticle Physics} {\bfseries 2022} (2022) 034} [\href{https://arxiv.org/abs/2011.02213}{{\ttfamily 2011.02213}}].

\bibitem{2022ApJ...941..110C}
P.~{Campeti} and E.~{Komatsu}, \emph{{New Constraint on the Tensor-to-scalar Ratio from the Planck and BICEP/Keck Array Data Using the Profile Likelihood}}, \href{https://doi.org/10.3847/1538-4357/ac9ea3}{\emph{The Astrophysical Journal} {\bfseries 941} (2022) 110} [\href{https://arxiv.org/abs/2205.05617}{{\ttfamily 2205.05617}}].

\bibitem{2022PhRvD.105h3524T}
M.~{Tristram}, A.J.~{Banday}, K.M.~{G{\'o}rski}, R.~{Keskitalo}, C.R.~{Lawrence}, K.J.~{Andersen} et~al., \emph{{Improved limits on the tensor-to-scalar ratio using BICEP and Planck data}}, \href{https://doi.org/10.1103/PhysRevD.105.083524}{\emph{Physical Review D} {\bfseries 105} (2022) 083524} [\href{https://arxiv.org/abs/2112.07961}{{\ttfamily 2112.07961}}].

\bibitem{1997PhRvD..55.5895T}
M.~{Tegmark}, \emph{{How to measure CMB power spectra without losing information}}, \href{https://doi.org/10.1103/PhysRevD.55.5895}{\emph{Physical Review D} {\bfseries 55} (1997) 5895} [\href{https://arxiv.org/abs/astro-ph/9611174}{{\ttfamily astro-ph/9611174}}].

\bibitem{2024JCAP...04..041C}
B.~{Costanza}, C.G.~{Sc{\'o}ccola} and M.~{Zaldarriaga}, \emph{{Enhancing CMB map reconstruction and power spectrum estimation with convolutional neural networks}}, \href{https://doi.org/10.1088/1475-7516/2024/04/041}{\emph{Journal of Cosmology and Astroparticle Physics} {\bfseries 2024} (2024) 041} [\href{https://arxiv.org/abs/2312.09943}{{\ttfamily 2312.09943}}].

\bibitem{2025JCAP...05..058C}
B.~{Costanza}, C.G.~{Sc{\'o}ccola} and M.~{Zaldarriaga}, \emph{{DeepWiener: neural networks for CMB polarization maps and power spectrum computation}}, \href{https://doi.org/10.1088/1475-7516/2025/05/058}{\emph{Journal of Cosmology and Astroparticle Physics} {\bfseries 2025} (2025) 058} [\href{https://arxiv.org/abs/2412.10580}{{\ttfamily 2412.10580}}].

\bibitem{2023BAAA...64..193C}
M.B.~{Costanza}, C.G.~{Sc{\'o}ccola} and M.~{Zaldarriaga}, \emph{{Wiener Filter for cosmic microwave background maps using neural networks}}, {\emph{Boletin de la Asociacion Argentina de Astronomia La Plata Argentina} {\bfseries 64} (2023) 193}.

\bibitem{1995ApJ...449..446Z}
S.~{Zaroubi}, Y.~{Hoffman}, K.B.~{Fisher} and O.~{Lahav}, \emph{{Wiener Reconstruction of the Large-Scale Structure}}, \href{https://doi.org/10.1086/176070}{\emph{The Astrophysical Journal} {\bfseries 449} (1995) 446} [\href{https://arxiv.org/abs/astro-ph/9410080}{{\ttfamily astro-ph/9410080}}].

\bibitem{Wiener1949}
N.~Wiener, \emph{Extrapolation, interpolation, and smoothing of stationary time series. Vol. 2}, MIT press, Cambridge, MA (1949).

\bibitem{Seljak:1997wx}
U.~Seljak, \emph{{Cosmography and power spectrum estimation: a unified approach}}, \href{https://doi.org/10.1086/306019}{\emph{The Astrophysical Journal} {\bfseries 503} (1998) 492} [\href{https://arxiv.org/abs/astro-ph/9710269}{{\ttfamily astro-ph/9710269}}].

\bibitem{2017JCAP...12..009S}
U.~{Seljak}, G.~{Aslanyan}, Y.~{Feng} and C.~{Modi}, \emph{{Towards optimal extraction of cosmological information from nonlinear data}}, \href{https://doi.org/10.1088/1475-7516/2017/12/009}{\emph{Journal of Cosmology and Astroparticle Physics} {\bfseries 2017} (2017) 009} [\href{https://arxiv.org/abs/1706.06645}{{\ttfamily 1706.06645}}].

\bibitem{2019JCAP...10..035H}
B.~{Horowitz}, U.~{Seljak} and G.~{Aslanyan}, \emph{{Efficient optimal reconstruction of linear fields and band-powers from cosmological data}}, \href{https://doi.org/10.1088/1475-7516/2019/10/035}{\emph{Journal of Cosmology and Astroparticle Physics} {\bfseries 2019} (2019) 035} [\href{https://arxiv.org/abs/1810.00503}{{\ttfamily 1810.00503}}].

\bibitem{2001PhRvD..64h3003W}
B.D.~{Wandelt}, E.~{Hivon} and K.M.~{G{\'o}rski}, \emph{{Cosmic microwave background anisotropy power spectrum statistics for high precision cosmology}}, \href{https://doi.org/10.1103/PhysRevD.64.083003}{\emph{Physical Review D} {\bfseries 64} (2001) 083003} [\href{https://arxiv.org/abs/astro-ph/0008111}{{\ttfamily astro-ph/0008111}}].

\bibitem{2019MNRAS.484.4127A}
D.~{Alonso}, J.~{Sanchez}, A.~{Slosar} and {LSST Dark Energy Science Collaboration}, \emph{{A unified pseudo-C$_{{\ensuremath{\ell}}}$ framework}}, \href{https://doi.org/10.1093/mnras/stz093}{\emph{MNRAS} {\bfseries 484} (2019) 4127} [\href{https://arxiv.org/abs/1809.09603}{{\ttfamily 1809.09603}}].

\bibitem{2020ApJ...903..104P}
M.A.~{Petroff}, G.E.~{Addison}, C.L.~{Bennett} and J.L.~{Weiland}, \emph{{Full-sky Cosmic Microwave Background Foreground Cleaning Using Machine Learning}}, \href{https://doi.org/10.3847/1538-4357/abb9a7}{\emph{The Astrophysical Journal} {\bfseries 903} (2020) 104} [\href{https://arxiv.org/abs/2004.11507}{{\ttfamily 2004.11507}}].

\bibitem{2015arXiv150504597R}
O.~{Ronneberger}, P.~{Fischer} and T.~{Brox}, \emph{{U-Net: Convolutional Networks for Biomedical Image Segmentation}}, \href{https://doi.org/10.48550/arXiv.1505.04597}{\emph{arXiv e-prints} (2015) arXiv:1505.04597} [\href{https://arxiv.org/abs/1505.04597}{{\ttfamily 1505.04597}}].

\bibitem{2020arXiv201215000D}
M.~{Defferrard}, M.~{Milani}, F.~{Gusset} and N.~{Perraudin}, \emph{{DeepSphere: a graph-based spherical CNN}}, \href{https://doi.org/10.48550/arXiv.2012.15000}{\emph{arXiv e-prints} (2020) arXiv:2012.15000} [\href{https://arxiv.org/abs/2012.15000}{{\ttfamily 2012.15000}}].

\bibitem{2022ApJS..260...13W}
G.-J.~{Wang}, H.-L.~{Shi}, Y.-P.~{Yan}, J.-Q.~{Xia}, Y.-Y.~{Zhao}, S.-Y.~{Li} et~al., \emph{{Recovering the CMB Signal with Machine Learning}}, \href{https://doi.org/10.3847/1538-4365/ac5f4a}{\emph{The Astrophysical Journals} {\bfseries 260} (2022) 13} [\href{https://arxiv.org/abs/2204.01820}{{\ttfamily 2204.01820}}].

\bibitem{2005ApJ...622..759G}
K.M.~{G{\'o}rski}, E.~{Hivon}, A.J.~{Banday}, B.D.~{Wandelt}, F.K.~{Hansen}, M.~{Reinecke} et~al., \emph{{HEALPix: A Framework for High-Resolution Discretization and Fast Analysis of Data Distributed on the Sphere}}, \href{https://doi.org/10.1086/427976}{\emph{The Astrophysical Journal} {\bfseries 622} (2005) 759} [\href{https://arxiv.org/abs/astro-ph/0409513}{{\ttfamily astro-ph/0409513}}].

\bibitem{1998PhRvD..57.2117B}
J.R.~{Bond}, A.H.~{Jaffe} and L.~{Knox}, \emph{{Estimating the power spectrum of the cosmic microwave background}}, \href{https://doi.org/10.1103/PhysRevD.57.2117}{\emph{Physical Review D} {\bfseries 57} (1998) 2117} [\href{https://arxiv.org/abs/astro-ph/9708203}{{\ttfamily astro-ph/9708203}}].

\bibitem{2002A&A...395.1077C}
M.R.~{Calabretta} and E.W.~{Greisen}, \emph{{Representations of celestial coordinates in FITS}}, \href{https://doi.org/10.1051/0004-6361:20021327}{\emph{\aap} {\bfseries 395} (2002) 1077} [\href{https://arxiv.org/abs/astro-ph/0207413}{{\ttfamily astro-ph/0207413}}].

\bibitem{2026JCAP...05..032R}
M.~{Regnier}, T.~{Laclavere}, J.-C.~{Hamilton}, E.~{Bunn}, V.~{Chabirand}, P.~{Chanial} et~al., \emph{{Spectral imaging with QUBIC: building frequency maps from Time-Ordered-Data using Bolometric Interferometry}}, \href{https://doi.org/10.1088/1475-7516/2026/05/032}{\emph{Journal of Cosmology and Astroparticle Physics} {\bfseries 2026} (2026) 032} [\href{https://arxiv.org/abs/2409.18698}{{\ttfamily 2409.18698}}].

\bibitem{2022JCAP...04..035M}
L.~{Mousset}, M.M.~{Gamboa Lerena}, E.S.~{Battistelli}, P.~{de Bernardis}, P.~{Chanial}, G.~{D'Alessandro} et~al., \emph{{QUBIC II: Spectral polarimetry with bolometric interferometry}}, \href{https://doi.org/10.1088/1475-7516/2022/04/035}{\emph{Journal of Cosmology and Astroparticle Physics} {\bfseries 2022} (2022) 035} [\href{https://arxiv.org/abs/2010.15119}{{\ttfamily 2010.15119}}].

\bibitem{Zonca2019}
A.~Zonca, L.~Singer, D.~Lenz, M.~Reinecke, C.~Rosset, E.~Hivon et~al., \emph{healpy: equal area pixelization and spherical harmonics transforms for data on the sphere in python}, \href{https://doi.org/10.21105/joss.01298}{\emph{Journal of Open Source Software} {\bfseries 4} (2019) 1298}.

\bibitem{2019arXiv190505846M}
M.~{M{\"u}nchmeyer} and K.M.~{Smith}, \emph{{Fast Wiener filtering of CMB maps with Neural Networks}}, \href{https://doi.org/10.48550/arXiv.1905.05846}{\emph{arXiv e-prints} (2019) arXiv:1905.05846} [\href{https://arxiv.org/abs/1905.05846}{{\ttfamily 1905.05846}}].

\bibitem{2019arXiv190710902A}
T.~{Akiba}, S.~{Sano}, T.~{Yanase}, T.~{Ohta} and M.~{Koyama}, \emph{{Optuna: A Next-generation Hyperparameter Optimization Framework}}, \href{https://doi.org/10.48550/arXiv.1907.10902}{\emph{arXiv e-prints} (2019) arXiv:1907.10902} [\href{https://arxiv.org/abs/1907.10902}{{\ttfamily 1907.10902}}].

\bibitem{2014arXiv1412.6980K}
D.P.~{Kingma} and J.~{Ba}, \emph{{Adam: A Method for Stochastic Optimization}}, \href{https://doi.org/10.48550/arXiv.1412.6980}{\emph{arXiv e-prints} (2014) arXiv:1412.6980} [\href{https://arxiv.org/abs/1412.6980}{{\ttfamily 1412.6980}}].

\bibitem{2017arXiv170807120S}
L.N.~{Smith} and N.~{Topin}, \emph{{Super-Convergence: Very Fast Training of Neural Networks Using Large Learning Rates}}, \href{https://doi.org/10.48550/arXiv.1708.07120}{\emph{arXiv e-prints} (2017) arXiv:1708.07120} [\href{https://arxiv.org/abs/1708.07120}{{\ttfamily 1708.07120}}].

\bibitem{Kogut_2003}
A.~Kogut, D.N.~Spergel, C.~Barnes, C.L.~Bennett, M.~Halpern, G.~Hinshaw et~al., \emph{First-year wilkinson microwave anisotropy probe (wmap)* observations: Temperature-polarization correlation}, \href{https://doi.org/10.1086/377219}{\emph{The Astrophysical Journal Supplement Series} {\bfseries 148} (2003) 161}.

\bibitem{2009PhRvD..79l3515G}
J.~{Grain}, M.~{Tristram} and R.~{Stompor}, \emph{{Polarized CMB power spectrum estimation using the pure pseudo-cross-spectrum approach}}, \href{https://doi.org/10.1103/PhysRevD.79.123515}{\emph{Physical Review D} {\bfseries 79} (2009) 123515} [\href{https://arxiv.org/abs/0903.2350}{{\ttfamily 0903.2350}}].

\bibitem{2024A&A...686A..16W}
K.~{Wolz}, S.~{Azzoni}, C.~{Herv{\'\i}as-Caimapo}, J.~{Errard}, N.~{Krachmalnicoff}, D.~{Alonso} et~al., \emph{{The Simons Observatory: Pipeline comparison and validation for large-scale B-modes}}, \href{https://doi.org/10.1051/0004-6361/202346105}{\emph{\aap} {\bfseries 686} (2024) A16} [\href{https://arxiv.org/abs/2302.04276}{{\ttfamily 2302.04276}}].

\bibitem{2026JCAP...04..051A}
I.~{Abril-Cabezas}, S.~{Adachi}, P.~{Ade}, A.E.~{Adler}, P.~{Agrawal}, J.~{Aguirre} et~al., \emph{{The Simons Observatory: forecasted constraints on primordial gravitational waves with the expanded array of Small Aperture Telescopes}}, \href{https://doi.org/10.1088/1475-7516/2026/04/051}{\emph{\jcap} {\bfseries 2026} (2026) 051} [\href{https://arxiv.org/abs/2512.15833}{{\ttfamily 2512.15833}}].

\bibitem{2011ascl.soft02026L}
A.~{Lewis} and A.~{Challinor}, ``{CAMB: Code for Anisotropies in the Microwave Background}.'' Astrophysics Source Code Library, record ascl:1102.026, Feb., 2011.

\bibitem{2021JCAP...05..057T}
J.~{Torrado} and A.~{Lewis}, \emph{{Cobaya: code for Bayesian analysis of hierarchical physical models}}, \href{https://doi.org/10.1088/1475-7516/2021/05/057}{\emph{Journal of Cosmology and Astroparticle Physics} {\bfseries 2021} (2021) 057} [\href{https://arxiv.org/abs/2005.05290}{{\ttfamily 2005.05290}}].

\bibitem{2019ascl.soft10019T}
J.~{Torrado} and A.~{Lewis}, ``{Cobaya: Bayesian analysis in cosmology}.'' Astrophysics Source Code Library, record ascl:1910.019, Oct., 2019.

\end{thebibliography}\endgroup


%\begin{thebibliography}{99}

%\bibitem{a}
%Author, \emph{Title}, \emph{J. Abbrev.} {\bf vol} (year) pg.

%\bibitem{b}
%Author, \emph{Title},
%arxiv:1234.5678.

%\bibitem{c}
%Author, \emph{Title},
%Publisher (year).

% Please avoid comments such as "For a review'', "For some examples",
% "and references therein" or move them in the text. In general,
% please leave only references in the bibliography and move all
% accessory text in footnotes.

% Also, please have only one work for each \bibitem.

%\end{thebibliography}
\end{document}